%% file: main.tex
\documentclass[a4paper,11pt]{article}
\usepackage{jheppub}

\usepackage{hyperref}
\usepackage{graphicx}
\usepackage[utf8]{inputenc}
\usepackage{xspace}
\usepackage{amsmath,amssymb}
\usepackage{bbm}
\usepackage{xcolor}
\usepackage{booktabs}
\usepackage{subcaption}
\usepackage{mathtools}
\usepackage[ruled,norelsize]{algorithm2e}
\usepackage{empheq}
\usepackage{cancel}
\usepackage{multirow}
\usepackage{slashed}
\usepackage{bbold}

\newcommand{\GeV}{\;\mathrm{GeV}}

\renewcommand{\d}{\mathrm{d}}
\renewcommand{\:}{\hspace{0.8pt}}
\renewcommand{\.}{\hspace{0.3pt}}

\allowdisplaybreaks

\makeatletter
\g@addto@macro\bfseries{\boldmath}
\makeatother
\DeclareFontFamily{U}{rcjhbltx}{}
\DeclareFontShape{U}{rcjhbltx}{m}{n}{<->rcjhbltx}{}
\title{The C-parameter in $e^+e^-$ at N\textsuperscript{4}LL\,+\,${\cal O}(\alpha_s^3)$}

\author[a]{Samuel Abreu,}
\author[b]{Luca Buonocore,}
\author[c,d]{Emmet P. Byrne,}
\author[e]{Julian Y. Eicher,}
\author[f]{Jonathan R. Gaunt,}
\author[b]{Matteo Marcoli,}
\author[b]{Pier Francesco Monni}

\affiliation[a]{
Departamento de F\'isica Te\'orica y del Cosmos, Universidad de Granada, Campus de Fuentenueva, E-18071 Granada, Spain}
\affiliation[b]{CERN, Theoretical Physics Department, CH-1211 Geneva 23, Switzerland}
\affiliation[c]{Department of
  Physics and Astronomy, University of Manchester, Manchester M13 9PL, United Kingdom}
\affiliation[d]{Higgs Centre for Theoretical Physics, School of Physics and Astronomy, The University of Edinburgh, Edinburgh EH9 3FD, Scotland, UK}
\affiliation[e]{Albert Einstein Center for Fundamental Physics, Institut für Theoretische Physik,
Universität Bern, Sidlerstrasse 5, CH-3012 Bern, Switzerland}  
\affiliation[f]{Department of Physics, University of Cyprus, Nicosia 1678, Cyprus}

\emailAdd{samuel.abreu@cern.ch}
\emailAdd{luca.buonocore@cern.ch}
\emailAdd{emmet.byrne@ed.ac.uk}
\emailAdd{julian.eicher@unibe.ch}
\emailAdd{jonathan.richard.gaunt@cern.ch}
\emailAdd{matteo.marcoli@cern.ch}
\emailAdd{pier.monni@cern.ch}

\preprint{CERN-TH-2026-241}
\abstract{
Precision event shapes are a cornerstone of the QCD programme at future lepton colliders. In this work, we take a key step in this direction by computing the three-loop soft function for the C-parameter. The calculation is performed with a recently developed semi-numerical method for dipole soft functions and provides one of the final ingredients for N$^4$LL resummation in soft-collinear effective theory, up to the still-unknown five-loop cusp anomalous dimension for which a numerical estimate is available. We then present the first C-parameter predictions at this perturbative order matched to an ${\cal O}(\alpha_s^3)$ fixed-order calculation. We assess the numerical impact of the N$^4$LL corrections, and demonstrate that the remaining dependence on the unknown five-loop cusp anomalous dimension is negligible for lepton-collider phenomenology. Our results position the C-parameter as a key benchmark for future high-precision event-shape studies.}

\keywords{}
\begin{document}
\setlength{\parskip}{0pt}
\maketitle
\flushbottom

\section{Introduction}
\label{sec:intro}
\input{Sections/1-introduction}

\section{Factorisation for the C-parameter distribution}
\label{sec:factorization}
\input{Sections/2-factorization}

\section{The soft function at \texorpdfstring{N$^3$LO}{N3LO}}
\label{sec:soft}
\input{Sections/3-soft_function}

\section{\texorpdfstring{N$^4$LL}{N4LL} resummation for the C-parameter}
\label{sec:resummation}
\input{Sections/4-resummation}

\section{Matching to ${\cal O}(\alpha_s^3)$ fixed-order perturbation theory}
\label{sec:matching}

\input{Sections/5-matching}

\section{Conclusions}
\label{sec:conclusions}
\input{Sections/6-conclusions}

\section*{Acknowledgments}

 We are grateful to Gherardo Vita for numerical cross checks of the three-loop soft function presented in this work and several discussions.
 The work of S.A.~is supported by the Ram\'on y Cajal program under grant RYC2024-048348-I.
 The work of L.B., J.E. and P.M. is funded by the European Union (ERC, grant agreement No. 101044599). The work of E.B. is funded by the ERC Consolidator Grant No. 101169614. Views and opinions expressed are however those of the authors only and do not necessarily reflect those of the European Union or the European Research Council Executive Agency. Neither the European Union nor the granting authority can be held responsible for them.

\section*{Note added}
While this article was being finalised, Ref.~\cite{aglietti2026} published a similar calculation. The quoted results for the ${\cal O}(\alpha_s^3)$ constants are compatible with our findings, though their conclusions on the theory uncertainties and impact of the resummation scheme differ significantly from ours. We defer a thorough comparison of our predictions to future work.

\appendix

\input{Sections/99-appendix}

\bibliographystyle{JHEP} \bibliography{jet}
\end{document}

%% file: Sections/1-introduction.tex
Event-shape observables in $e^+e^-$ annihilation have played a central role in precision tests of Quantum Chromodynamics (QCD). Their simple experimental definition, combined with a detailed theoretical understanding of their infrared structure, makes them particularly well suited for determinations of the strong coupling, studies of hadronisation, and precision tests of perturbative QCD. These features will become increasingly important at future high-luminosity lepton colliders, where the experimental precision on inclusive hadronic observables is expected to substantially exceed that achieved at LEP. Fully exploiting this potential requires perturbative predictions with correspondingly high logarithmic and fixed-order accuracy.

Among the classic event shapes, the C-parameter~\cite{Ellis:1980wv} provides an especially useful probe of QCD radiation. It is defined in terms of the eigenvalues $e_i$ of the linearised momentum tensor $\Theta^{\alpha\beta}$~\cite{Parisi:1978eg,Donoghue:1979vi} as
\begin{equation}
    C = 3\left(e_1 e_2 + e_1 e_3 + e_2 e_3\right)\,,\qquad \Theta^{\alpha\beta} = \frac{1}{\sum_i |\vec{p}_i| }\sum_{i}\frac{\vec{p}^{\,\alpha}_i\,\vec{p}^{\,\beta}_i }{|\vec{p}_i|}\,.
\end{equation}
In the dijet region, $C\to 0$, the perturbative expansion is dominated by Sudakov logarithms, which must be resummed to all orders. 
High-order resummed predictions for the C-parameter have a long history. 
At leading power in the dijet limit, the resummation of the cross section has been studied using different methods~\cite{Catani:1992ua,Catani:1998sf,Banfi:2001bz,Gardi:2003iv,Banfi:2014sua,Hoang:2014wka,Fox:2025vxj}, both for $Z$ and Higgs boson decays. Within soft-collinear effective theory (SCET), the cross section factorises into building blocks describing the propagation of hard, collinear and soft modes and the resummation is achieved via renormalisation-group evolution.
In this formalism, the distribution has previously been studied at N$^3$LL accuracy~\cite{Hoang:2014wka}. 
Extending this result to N$^4$LL requires a substantial increase in the perturbative information entering the factorisation theorem. At N$^4$LL, the cusp anomalous dimension is required through five loops, the non-cusp anomalous dimensions and QCD beta function through four and five loops, respectively, and the hard, jet and soft boundary terms through three loops. Most of these ingredients are now available: the beta function is known to five loops~\cite{Baikov:2016tgj, Chetyrkin:2017bjc, Luthe:2017ttg, Herzog:2017ohr}, the relevant non-cusp anomalous dimensions to four loops~\cite{vonManteuffel:2020vjv, Agarwal:2021zft, Duhr:2022cob, Gehrmann:2026qbl}, and the boundary conditions for the hard and quark jet functions to four and three loops, respectively~\cite{Bruser:2018rad, Baikov:2009bg, Gehrmann:2010ue, Lee:2022nhh}. The only ingredients not previously available for a complete C-parameter analysis at this accuracy were the five-loop cusp anomalous dimension and the three-loop C-parameter soft function. These are currently known to four~\cite{Henn:2019swt,vonManteuffel:2020vjv} and two~\cite{Bell:2018oqa,Bennett:2025jli} loops, respectively.
In a parallel line of research, the resummation of the C-parameter near the Sudakov shoulder (i.e. $C\to 3/4$) has been also studied in Refs.~\cite{Catani:1997xc,Schwartz:2026ekw}, and the corresponding non-perturbative corrections have been investigated in Refs.~\cite{Luisoni:2020efy,Caola:2021kzt,Caola:2022vea,Farren-Colloty:2025amh}.
Finally, this observable has been also employed in extractions of the strong coupling constant, performed in Refs.~\cite{Hoang:2015hka,Nason:2023asn,Nason:2025qbx}.

In this article we present the first computation of the three-loop dijet soft function for the C-parameter. We employ the recently developed semi-numerical strategy for dipole soft functions~\cite{Bennett:2025jli,Buonocore:2026yai,Abreu:2026oxj}, in which the soft function is decomposed into an analytically tractable inclusive contribution and a finite correction that can be evaluated numerically. The inclusive approximation captures the ultraviolet singular structure of the full result, leaving a correction that is finite in four dimensions and is therefore particularly suitable for numerical integration. Together with the presently available estimate for the five-loop cusp anomalous dimension~\cite{Herzog:2018kwj}, this completes the ingredients needed for N$^4$LL resummation.

We then construct the C-parameter distribution at N$^4$LL accuracy. To assess the intrinsic ambiguity associated with the organisation of the resummation beyond the nominal logarithmic order, we implement the calculation in three different ways. Two formulations are based on resummation in Laplace space and differ in the treatment of the inverse transform, which is performed either numerically using the Minimal Prescription or analytically. A third formulation performs the resummation directly in C-parameter space. We verify explicitly that the differences between these implementations are parametrically beyond N$^4$LL accuracy. This comparison also provides a useful quantitative handle on resummation-scheme uncertainties, which have recently received renewed attention in precision studies of event shapes~\cite{Buonocore:2026kgu}.

Finally, we match the resummed result to the fixed-order C-parameter distribution through $\mathcal{O}(\alpha_s^3)$, obtaining the first N$^4$LL+$\mathcal{O}(\alpha_s^3)$ prediction for this observable. We also investigate the residual dependence on the presently unknown exact five-loop cusp anomalous dimension. Using the available estimate, we find that its numerical impact is very small over the phenomenologically relevant region, so that it does not constitute a limiting source of uncertainty for future applications. In the following we refer to this prediction as N$^4$LL, using the numerical estimate for the five-loop cusp coefficient. The resulting prediction represents an important step towards precision analyses of event shapes at future lepton colliders.

The paper is organised as follows. In Section~\ref{sec:factorization} we review the SCET factorisation theorem for the C-parameter and collect the perturbative ingredients required for N$^4$LL accuracy. In Section~\ref{sec:soft} we present the computation of the three-loop soft function. Section~\ref{sec:resummation} discusses the different implementations of the N$^4$LL resummation and compares their logarithmic accuracy and numerical behaviour. In Section~\ref{sec:matching} we match the resummed prediction to the $\mathcal{O}(\alpha_s^3)$ fixed-order result. We conclude in Section~\ref{sec:conclusions}. The perturbative coefficients and resummation functions used throughout the calculation are collected in Appendix~\ref{app:constants} and in the ancillary files distributed with this article.

%% file: Sections/2-factorization.tex
The factorisation of event shapes in Soft Collinear Effective Theory~\cite{Bauer:2000ew, Bauer:2001yt, Bauer:2000yr,Beneke:2002ph,Beneke:2002ni} has been studied in Refs.~\cite{Lee:2006nr, Bauer:2008dt, Hornig:2009vb}. At leading power in the SCET power counting, the differential cross section for the C-parameter in the dijet limit $C \rightarrow  0$ can be written as~\cite{Hoang:2014wka}
\begin{equation}
    \frac{1}{\sigma_0} \frac{\d \sigma}{\d C} \, = \, H(Q, \mu) \int \d s_1 \: \d s_2 \, \d k \, J(s_1, \mu) \, J(s_2, \mu) \, S(k, \mu) \, \delta \bigg[ C - 6 \bigg( \frac{s_1 + s_2}{Q^2} + \frac{k}{Q} \bigg) \bigg] \, ,
    \label{eq:factorization}
\end{equation}
where $H$ is the hard function encoding the virtual corrections to $e^+ e^- \rightarrow q \: \Bar{q}$ at centre-of-mass energy $Q$; the quark jet functions $J$ describe collinear radiation along the light-like directions $n$ and $\Bar{n}$; and $S$ denotes the soft function describing low-energy wide-angle emissions between the two jets. The distribution is normalised to the Born-level cross section $\sigma_0$, and the hard, jet and soft functions depend on an arbitrary renormalisation scale $\mu$. The factorisation in Eq.~\eqref{eq:factorization} is based on the observation that the problem depends on three separate mass scales with a distinct hierarchy:
\begin{equation}
    \mu_H \sim Q \, , \qquad \mu_J \sim Q \sqrt{\frac{C}{6}} \, , \qquad \mu_S \sim Q \: \frac{C}{6} \, , \qquad \mu_H \gg \mu_J \gg \mu_S \, .
\end{equation}
Each of the hard, jet and soft functions then depends on logarithms of the form $\ln \mu/\mu_F$, with $F \in \{H, J, S\}$. At their natural scales $\mu = \mu_F$, each ingredient is free of large logarithms to all orders in perturbation theory. In such a $\mathrm{SCET_I}$ setup, one can use the renormalisation group equations to resum the large logarithms by evolving each contribution from its natural, canonical scale to a common scale, as outlined below.

It is convenient to introduce the reduced C-parameter\footnote{The reduced C-parameter is conventionally denoted by $\widetilde{C} = C/6$; however, we choose the symbol $\tau_C$ in order to avoid a clash of notation with the Laplace transform.} $\tau_C = C/6$, in terms of which the differential cross section reads
\begin{equation}
    \frac{1}{\sigma_0} \frac{\d \sigma}{\d \tau_C} \, = \, H(Q, \mu) \int \d s_1 \: \d s_2 \, \d k \, J(s_1, \mu) \, J(s_2, \mu) \, S(k, \mu) \, \delta \bigg( \tau_C - \frac{s_1 + s_2}{Q^2} - \frac{k}{Q} \bigg) \, .
    \label{eq:xs}
\end{equation}
The cumulative distribution then takes the form
\begin{align}
    \Sigma(\tau_C) \, &= \, \frac{1}{\sigma_0} \int_0^{\tau_C} \frac{\d \sigma}{\d \tau_C'} \, \d \tau_C' \notag \\[4pt]
    &= \, H(Q, \mu) \int \d s_1 \: \d s_2 \, \d k \, J(s_1, \mu) \, J(s_2, \mu) \, S(k, \mu) \, \Theta \bigg( \tau_C - \frac{s_1 + s_2}{Q^2} - \frac{k}{Q} \bigg) \, .
\end{align}
The differential distribution can be obtained from the cumulant by differentiating with respect to $C$,
\begin{equation}
    \frac{1}{\sigma_0} \frac{\d \sigma}{\d C} = \frac{1}{6} \frac{\d \Sigma(\tau_C)}{\d \tau_C} \bigg|_{\tau_C = C/6} \, .
\end{equation}
We may rewrite the $\Theta$-function using the following integral representation
\begin{equation}
    \Theta \bigg( \tau_C - \frac{s_1 + s_2}{Q^2} - \frac{k}{Q} \bigg) = \frac{1}{2\pi i} \int_\mathcal{C} \frac{\d N}{N} \, \exp \bigg[ N \bigg( \tau_C - \frac{s_1 + s_2}{Q^2} - \frac{k}{Q} \bigg) \bigg] \, ,
\end{equation}
where $\mathcal{C}$ is a Bromwich contour with $\operatorname{Re} N = c > 0$, lying to the right of the pole at $N=0$. Then the cumulant can be written in factorised form as
\begin{align}
    \Sigma(\tau_C) \, &=  \, \frac{H(Q, \mu)}{2\pi i} \int_\mathcal{C} \frac{\d N}{N} \, e^{\tau_C N} \bigg[ \int_0^\infty \d s \, e^{-N s/Q^2} \, J(s, \mu) \bigg]^2 \int_0^\infty \d k \, e^{-N k/Q} S(k, \mu) \notag \\[8pt]
    &= \, \frac{H(Q, \mu)}{2\pi i} \int_\mathcal{C} \frac{\d N}{N} \, e^{\tau_C N}  \widetilde{J}^2(N, \mu) \, \widetilde{S} (N, \mu) \, .
    \label{eq:cumulant_laplace}
\end{align}
Here we have further rescaled $\tau_i = s_i/Q^2$ as well as $\tau_s = k/Q$, and identified the Laplace-transformed soft and jet functions
\begin{equation}
    \widetilde{J}(N, \mu) = Q^2 \int_0^\infty \d \tau_i \, e^{-N \tau_i} J(Q^2 \tau_i, \mu) \, , \qquad 
    \widetilde{S}(N, \mu) = Q \int_0^\infty \d \tau_s \, e^{-N \tau_s} S(Q \tau_s, \mu) \, .
\end{equation}
The convolutions in Eq.~\eqref{eq:factorization} thus turn into simple products in Laplace space. The Laplace representation in Eq.~\eqref{eq:cumulant_laplace} makes explicit that the cross section is determined by three independent perturbative objects: the hard function, the inclusive quark jet function, and the C-parameter soft function. The hard function is obtained from the matching coefficient of the QCD vector current onto the corresponding SCET current. The jet function is defined by the following operator matrix element~\cite{Becher:2006qw}
\begin{equation}
    J(s) = \frac{1}{\pi N_c} \, \mathrm{Im} \bigg[ \frac{i}{(\bar{n} \cdot p)} \int \d^d x \, e^{- i p \cdot x} \, \mathrm{Tr} \, \Big \langle 0 \: \Big \vert \: \mathbf{T} \Big\{ \frac{\slashed{\Bar{n}}}{4} \, \chi_n(0) \: \Bar{\chi}_n(x) \Big\} \Big \vert \: 0 \Big \rangle \bigg] \, ,
\end{equation}
where $\mathbf{T}$ denotes the time-ordering operator, $p^\mu$ is the jet momentum with $s \equiv p^2$, and $\chi_n(x) = W_n^\dagger(x) \: \xi_n(x)$ is the gauge-invariant collinear building block in SCET, defined as the product of a collinear Wilson line $W_n^\dagger$ and the collinear quark field $\xi_n$. The trace is taken over colour and spin indices. The operator definition of the soft function reads
\begin{equation}
    S(k) = \frac{1}{N_c} \, \mathrm{Tr} \, \Big \langle 0 \: \Big \vert \: \overline{\mathbf{T}} \big[ Y_{\Bar{n}}^\dagger(0) \: Y_n(0) \big] \: \delta(k - \hat{k}_C) \: \mathbf{T} \big[ Y_n^\dagger(0) \: Y_{\Bar{n}}(0) \big] \: \Big \vert \: 0 \Big \rangle \, ,
    \label{eq:soft_function_operator}
\end{equation}
where $\overline{\mathbf{T}}$ denotes anti-time ordering, and $Y_n$ and $Y_{\Bar{n}}$ are soft Wilson lines in the $n$- and $\Bar{n}$-directions, respectively. They describe the eikonal interaction of soft gluons with the energetic quark and antiquark and are defined as
\begin{equation}
    Y_n(x) = \mathbf{P} \exp \bigg[ i g \int_0^\infty \d s \, n \cdot A^a_s(x+sn) \, t^a \bigg] \, ,
\end{equation}
with an analogous definition for $Y_{\Bar{n}}$. Here $t^a$ are colour matrices in the fundamental representation, $\mathbf{P}$ denotes the path-ordering operator, and $A^a_s$ is the soft gluon field. In Eq.~\eqref{eq:soft_function_operator}, the operator $\hat{k}_C$ acts on a state of $X$ soft particles $\vert X_s \rangle$ with momenta $p_1^\mu, \hdots , p_X^\mu$ by returning $Q$ times the value of the reduced C-parameter for that state:
\begin{equation}
    \delta(k - \hat{k}_C) \vert X_s \rangle = \delta \big( k - Q \: \tau_C(p_1, \hdots, p_X) \big) \vert X_s \rangle \, ,
\end{equation}
with
\begin{equation}
    \tau_C(p_1, \hdots, p_X) = \frac{1}{Q} \sum_{i=1}^X \frac{p_i^+ p_i^-}{p_i^+ + p_i^-} \, .
    \label{eq:tauC_measurement}
\end{equation}
Here, $p^+ = n \cdot p$ and $p^- = \Bar{n} \cdot p$ are the light-cone components of $p^\mu$ with respect to the light-like vectors $n^\mu = (1, \vec{n})$ and $\Bar{n}^\mu = (1, -\vec{n})$, such that
\begin{equation}
    p^\mu = p^- \, \frac{n^\mu}{2} + p^+ \, \frac{\Bar{n}^\mu}{2} + p_\perp^\mu \, , \qquad p^2 = p^+ p^- - p_T^2 \, ,
\end{equation}
with $p_T^2 = -p_\perp^2$.

Even though the factorised expression in Eq. \eqref{eq:cumulant_laplace} is independent of the renormalisation scale $\mu$, each of the hard, jet and soft functions separately contains logarithms of the ratio of $\mu$ to their respective natural scales. The dependence on the renormalisation scale is encoded in the renormalisation group equations (RGEs), which for the renormalised soft and jet functions are local (multiplicative) in Laplace space, i.e. 
\begin{align}
    \frac{\d \ln \widetilde{S}_\mathrm{ren}}{\d \ln \mu} &= 4 \Gamma_\mathrm{cusp} [\alpha_s(\mu)] \ln \frac{N_0 Q}{N \mu} + \gamma_S [\alpha_s(\mu)] \, , \label{eq:RGE} \\[6pt]
    \frac{\d \ln \widetilde{J}_\mathrm{ren}}{\d \ln \mu} &= -4 \Gamma_\mathrm{cusp} [\alpha_s(\mu)] \ln \sqrt{\frac{N_0}{N}} \frac{Q}{\mu} + \gamma_J [\alpha_s(\mu)] \, .
\end{align}
Here we use $N_0 = e^{-\gamma_E}$, where $\gamma_E = 0.57721...$ is the Euler-Mascheroni constant. Similarly, the hard function satisfies the RGE
\begin{align}
    \frac{\d \ln H_\mathrm{ren}}{\d \ln \mu} &= 4 \Gamma_\mathrm{cusp} [\alpha_s(\mu)] \ln \frac{Q}{\mu} + \gamma_H [\alpha_s(\mu)] \, .
    \label{eq:RGE-hard}
\end{align}
The solution of the RGEs can be written as an evolution from the characteristic scales $\mu_S$, $\mu_J$, $\mu_H$, where large logarithms are absent, to an arbitrary common scale $\mu$:
\begin{align}
    \widetilde{S}_\mathrm{ren}(N,\mu) &= U_S(\mu_S, \mu) \, \widetilde{S}_\mathrm{ren}(N,\mu_S) \, , \\[4pt]
    \widetilde{J}_\mathrm{ren}(N,\mu) &= U_J(\mu_J, \mu) \, \widetilde{J}_\mathrm{ren}(N,\mu_J) \, , \\[4pt]
    H_\mathrm{ren}(Q,\mu) &= U_H(\mu_H, \mu) H_\mathrm{ren}(Q,\mu_H) \, .
\end{align}
In this way, large logarithmic contributions are resummed in the evolution kernels, which are given by
\begin{align}
    U_S(\mu_S, \mu) &= \exp \Big\{ 4 \: \mathcal{S}(\mu_S, \mu) + \mathcal{A}_{\gamma_S}(\mu_S, \mu) \Big\} \bigg( \frac{N_0 Q}{N \mu_S} \bigg)^{4 \: \mathcal{A}_\Gamma(\mu_S, \mu)} \, , \\[4pt]
    U_J(\mu_J, \mu) &= \exp \Big\{ {-}4 \: \mathcal{S}(\mu_J, \mu) + \mathcal{A}_{\gamma_J}(\mu_J, \mu) \Big\} \bigg( \sqrt{\frac{N_0}{N}} \frac{Q}{\mu_J} \bigg)^{{-}4 \: \mathcal{A}_\Gamma(\mu_J, \mu)} \, , \\[4pt]
    U_H(\mu_H, \mu)&= \exp \Big\{ 4 \: \mathcal{S}(\mu_H, \mu) 
    + \mathcal{A}_{\gamma_H}(\mu_H, \mu) \Big\} \bigg( \frac{Q}{\mu_H} \bigg)^{4 \: \mathcal{A}_\Gamma(\mu_H, \mu)}\,.
\end{align}
The auxiliary functions $\mathcal{S}$ and $\mathcal{A}$ are defined as
\begin{align}
    \mathcal{S}(\nu, \mu) &= \int_{\alpha_s(\nu)}^{\alpha_s(\mu)} \d\alpha \, \frac{\Gamma_\mathrm{cusp}(\alpha)}{\beta(\alpha)} \int_\alpha^{\alpha_s(\nu)} \frac{\d\alpha'}{\beta(\alpha')} \, , \label{eq:S-kernel} \\[8pt]
    \mathcal{A}_{\gamma_F}(\nu, \mu) &= \int_{\alpha_s(\nu)}^{\alpha_s(\mu)} \d\alpha \, \frac{\gamma_F(\alpha)}{\beta(\alpha)} \ , \qquad \mathcal{A} _\Gamma(\nu, \mu) = \int_{\alpha_s(\nu)}^{\alpha_s(\mu)} \d\alpha \, \frac{\Gamma_\mathrm{cusp}(\alpha)}{\beta(\alpha)} \, . \label{eq:A-kernels}
\end{align}
Explicit results for the perturbative expansions of these functions required for N$^4$LL accuracy can be found in Appendix~\ref{app:constants}, along with all the necessary anomalous dimensions, the beta function and the running strong coupling. 

The cusp anomalous dimension appears in the RGEs as a universal object, and the non-cusp pieces of the anomalous dimension satisfy the following consistency relation between the hard, jet and soft sectors:
\begin{equation}
    \gamma_H + 2 \gamma_J + \gamma_S = 0 \, .
    \label{eq:gamma_sum}
\end{equation}
Table \ref{tab:resummation_accuracy} outlines the perturbative order to which each ingredient is required in order to reach a given level of logarithmic resummation accuracy.
\begin{table}[h]
\centering
\newlength{\colsep}
\setlength{\colsep}{26pt}
\renewcommand{\arraystretch}{1.2}
\begin{tabular}{@{}l@{\hspace{\colsep}}c@{\hspace{\colsep}}c@{\hspace{\colsep}}c@{\hspace{\colsep}}c@{}}
\toprule
Accuracy &
$\Gamma_{\rm cusp}(\alpha_s)$ &
$\gamma(\alpha_s)$ &
$\beta(\alpha_s)$ &
$H$, $J$, $S$ \\
\midrule
LL
& 1-loop
& --
& 1-loop
& tree \\
\addlinespace[2pt]
NLL
& 2-loop
& 1-loop
& 2-loop
& tree \\
\addlinespace[2pt]
NNLL
& 3-loop
& 2-loop
& 3-loop
& 1-loop \\
\addlinespace[2pt]
N$^{3}$LL
& 4-loop
& 3-loop
& 4-loop
& 2-loop \\
\addlinespace[2pt]
N$^{4}$LL
& 5-loop
& 4-loop
& 5-loop
& 3-loop \\
\bottomrule
\end{tabular}
\caption{Perturbative ingredients required for N$^k$LL resummation accuracy. The entries specify the necessary loop orders for the cusp anomalous dimension, the non-cusp anomalous dimensions, the QCD beta function, and the boundary constants of the hard, jet and soft functions.}
\label{tab:resummation_accuracy}
\end{table}
%
The only missing ingredients to resum the C-parameter distribution to N$^4$LL accuracy are the five-loop cusp anomalous dimension and the three-loop C-parameter soft function.
The phenomenological effect of $\Gamma_\mathrm{cusp}^{(4)}$ is expected to be small, and we keep the dependence on this quantity explicit in our results in order to assess its impact. For the central prediction we use the numerical estimate $\Gamma_\mathrm{cusp}^{(4)} = (0.7 \pm 0.5) \times 10^5$ for $n_f = 5$ obtained in Ref.~\cite{Herzog:2018kwj}.
The C-parameter soft function is currently known only at two loops. The two-loop boundary value was first extracted numerically in~\cite{Hoang:2014wka} via a fit using the \texttt{EVENT2} generator, then computed analytically in~\cite{Bell:2018oqa}, and more recently generalised to a broader class of C-angularities in~\cite{Bennett:2025jli}. The soft function is calculated at the three-loop level in this paper for the first time, and will be presented in the next section.

%% file: Sections/3-soft_function.tex

We now turn to the perturbative calculation of the C-parameter soft function. Its operator definition and measurement function are given in Eqs. \eqref{eq:soft_function_operator} and \eqref{eq:tauC_measurement}, respectively. The Laplace-transformed bare soft function
\begin{equation}
    \widetilde{S}(N) \, = \, Q \int_0^\infty \d \tau_s \, e^{-N \tau_s} S(Q \tau_s)
\end{equation}
admits a local multiplicative renormalisation of the UV divergences in terms of a renormalisation factor $Z_S$:
\begin{equation}
    \widetilde{S} = Z_S \: \widetilde{S}_\mathrm{ren} \, .
\end{equation}
Here and from now on, the dependence on the Laplace variable $N$ is suppressed. The above relation implies the RGE \eqref{eq:RGE} for the renormalised soft function. Both the bare and the renormalised soft functions satisfy the non-Abelian exponentiation theorem~\cite{Gatheral:1983cz, Frenkel:1984pz}, which states that at a given loop order, the logarithm of the soft function receives contributions only from the maximally non-Abelian colour structures (so-called webs). The remaining colour structures are generated by the exponentiation of lower-order webs. Therefore we may write
\begin{equation}
    \widetilde{S} = \exp \bigg\{ \sum_{n=1}^\infty \bigg( \frac{\alpha_s}{4\pi} \bigg)^n \tilde{s}^{(n)} \bigg\} \, , \qquad \widetilde{S}_\mathrm{ren} = \exp \bigg\{ \sum_{n=1}^\infty \bigg( \frac{\alpha_s(\mu)}{4\pi} \bigg)^n \tilde{s}_\mathrm{ren}^{(n)} \bigg\} \, ,
\end{equation}
where $\tilde{s}^{(n)}$ and $\tilde{s}^{(n)}_\mathrm{ren}$ denote the bare coefficient after coupling renormalisation and the fully renormalised coefficient, respectively. In Laplace space the webs take the form
\begin{equation}\label{eq:tilde_sn}
    \tilde{s}^{(n)} = \sum_{m=1}^n \int \bigg[ \prod_{i=1}^m \frac{\d^d k_i}{(2\pi)^{d-1}} \: \delta(k_i^2) \: \Theta(k_i^0) \bigg] \, \mathcal{M}_s^{(n-m)}(k_1, \hdots, k_m) \, e^{- N \tau_C(k_1, \hdots, k_m)} \, ,
\end{equation}
where the Laplace transform has turned the observable $\delta$-function into an exponential weight. Here $\mathcal{M}_s^{(n-m)}(k_1, \hdots, k_m)$ denotes the web part of the squared matrix element for the emission of $m$ soft partons at $(n-m)$ loops. The squared matrix elements follow from the corresponding soft currents, which are known at the required orders: at tree level for up to three emissions~\cite{Catani:1999ss, Catani:2019nqv, Catani:2022hkb, DelDuca:2022noh}, at one loop for up to two emissions~\cite{Catani:2000pi, Zhu:2020ftr, Czakon:2022dwk}, and at two loops for a single emission~\cite{Duhr:2013msa, Li:2013lsa, Dixon:2019lnw}. 

The RGE in Eq.~\eqref{eq:RGE} fixes the structure of the soft function to all orders. Therefore, we can fully determine the scale-dependent logarithmic part by solving the RGE order by order in perturbation theory. We expand the renormalised soft function in Laplace space as
\begin{equation}
    \widetilde{S}_\mathrm{ren} = \sum_{n=0}^\infty \bigg( \frac{\alpha_s(\mu)}{4\pi} \bigg)^n \widetilde{S}_\mathrm{ren}^{(n)} \, , \qquad \widetilde{S}_\mathrm{ren}^{(n)} = \widetilde{S}^{(n)}_0 + \sum_{k=1}^{2n} \widetilde{S}^{(n)}_k \ln^k \bigg( \frac{N_0 Q}{N \mu} \bigg) \, ,
    \label{eq:Stilde_expand}
\end{equation}
and for the anomalous dimensions we write
\begin{equation}
    \Gamma_\mathrm{cusp}(\alpha_s) = \sum_{n = 0}^{\infty} \bigg( \frac{\alpha_s}{4 \pi} \bigg)^{n + 1} \Gamma_\mathrm{cusp}^{(n)} \, , \qquad \gamma_S(\alpha_s) = \sum_{n = 0}^{\infty} \bigg( \frac{\alpha_s}{4 \pi} \bigg)^{n + 1} \gamma_S^{(n)} \, .
\end{equation}
After expanding both sides of the RGE in $\alpha_s(\mu)$ and taking into account the running of the coupling, we can recursively solve for $\widetilde{S}^{(n)}$ and express each order in terms of lower-loop contributions. Abbreviating the soft logarithm as $L_S = \ln \frac{N_0 Q}{N \mu}$, we obtain
\begin{equation}
\widetilde{S}_\mathrm{ren}^{(n+1)}(L_S) = \widetilde{S}^{(n+1)}_0 - \int_0^{L_S} \mathrm{d}\ell \sum_{m=0}^{n} \left[ 4 \: \Gamma_{\mathrm{cusp}}^{(n-m)} \, \ell + \gamma_S^{(n-m)} + 2m \: \beta_{n-m} \right] \widetilde{S}_\mathrm{ren}^{(m)}(\ell) \, .
\end{equation}
Starting from the leading-order boundary constant $\widetilde{S}^{(0)}_0 = 1$, the above equation can be integrated iteratively to fix all the logarithmic coefficients $\widetilde{S}^{(n)}_k$ with $k \geq 1$. 
We distinguish between the web coefficients $\tilde{s}^{(n)}$, which appear in the exponent of the soft function, and the fixed-order coefficients $\widetilde{S}^{(n)}$ of the soft function itself. The latter contains, in addition to the genuinely new $n$-loop webs, products of lower-order web coefficients generated by exponentiation:
\begin{align}
    \widetilde{S}^{(1)} &= \tilde{s}^{(1)} \, , \label{eq:web-exponentiation-1} \\
    \widetilde{S}^{(2)} &= \tilde{s}^{(2)} + \frac{1}{2} \big( \tilde{s}^{(1)} \big)^2 \, , \label{eq:web-exponentiation-2} \\
    \widetilde{S}^{(3)} &= \tilde{s}^{(3)} + \tilde{s}^{(1)} \tilde{s}^{(2)} + \frac{1}{6} \big( \tilde{s}^{(1)} \big)^3 \, . \label{eq:web-exponentiation-3}
\end{align}
These relations hold both for the bare and renormalised quantities. Expanding the renormalised webs in the soft logarithm as in Eq.~\eqref{eq:Stilde_expand},
\begin{equation}
    \tilde{s}^{(n)}_\mathrm{ren}(L_S) = \tilde{s}^{(n)}_0 + \sum_{k=1}^{n+1} \tilde{s}^{(n)}_k \, L_S^k \, ,
\end{equation}
the relations above hold separately for the constants $\tilde{s}^{(n)}_0$ and $\widetilde{S}^{(n)}_0$, and in the following we quote the web constants. The one-loop web constant follows from a straightforward calculation,
\begin{equation}
    \tilde{s}^{(1)}_0 = - \frac{\pi^2}{3} \, C_F \, .
\end{equation}
The two-loop web constant was computed analytically in Refs.~\cite{Bell:2018oqa, Bennett:2025jli}. In Laplace space it reads
\begin{align}
    \tilde{s}^{(2)}_0 &= \left( {-}\frac{2212}{81} - \frac{67}{9} \: \zeta_2 - \frac{770}{9} \: \zeta_3 + 78 \: \zeta_4 \right) C_A \: C_F \notag \\[3pt]
    &\, + \left( \frac{224}{81} + \frac{20}{9} \: \zeta_2 + \frac{280}{9} \: \zeta_3 \right) C_F \: T_F \: n_f \, .
\end{align}
We compute the previously unknown three-loop constant using the semi-numerical method for dipole soft functions which has previously been applied at two loops in Refs.~\cite{Bennett:2025jli, Buonocore:2026yai}. The key idea of the computational strategy is to decompose the bare soft function at the level of the exponent into the sum of an \textit{inclusive} piece $\tilde{s}^{(n)}_\mathrm{inc.}$ and a correction term $\Delta \tilde{s}^{(n)}$. Thus we separate the $n$-th perturbative order of the maximally non-Abelian contribution as
\begin{equation}\label{eq:decomposition_tsn}
    \tilde{s}^{(n)} = \tilde{s}^{(n)}_\mathrm{inc.} + \Delta \tilde{s}^{(n)} \, .
\end{equation}
The inclusive term corresponds to the soft function evaluated for a simplified reference observable which is only sensitive to the total momentum of the real radiation, i.e.
\begin{equation}
    \tau_C^\mathrm{inc.}(p_1, \hdots, p_X) = \frac{1}{Q} \frac{p^+ \, p^-}{p^+ + p^-} \, , \qquad p = \sum_{i=1}^X p_i \, .
\end{equation}
The advantages of considering such a decomposition are described in detail in Section 2.2 of Ref.~\cite{Buonocore:2026yai}. In short, the inclusive approximation captures all the UV divergences of the full soft function, which renders the correction term finite for $\epsilon \rightarrow 0$ after renormalisation of the coupling, and thus suitable for numerical evaluation. Furthermore, the inclusive piece can be related to the fully differential soft function $s_\mathrm{F.D.}$ via
\begin{equation}
    s^{(n)}_\mathrm{inc.}(\tau_C) = \int \d^dp \, s^{(n)}_\mathrm{F.D.}(p) \, \delta \bigg( \tau_C - \frac{1}{Q} \frac{p^+ \, p^-}{p^+ + p^-} \bigg) \, . \label{eq:inclusive}
\end{equation}
The fully differential soft function was calculated to two loops in Refs.~\cite{Li:2011zp, Li:2016axz}, and later to three loops in Refs.~\cite{Li:2016ctv, Moult:2022xzt}. The results in \cite{Moult:2022xzt} contain higher orders in the dimensional regulator $\epsilon$. They are given as an expansion in the bare coupling $a_s^0 = \alpha_s^0 S_\epsilon / (4 \pi)$ with $S_\epsilon = (4\pi)^\epsilon e^{-\epsilon\gamma_E}$ in the form
\begin{equation}
    s^{(n)}_{\rm F.D.}(p) = \mathcal{N}_\epsilon \left( p_T^2 \right)^{-2-(n-1) \: \epsilon} \mathcal{F}^{(n)}(x) \, , \qquad x = \frac{p^2}{p^+ p^-} \, ,
\end{equation}
with $0 \leq x \leq 1$. The normalisation $\mathcal{N}_\epsilon = (4\pi)^2 S_\epsilon^{-1}/(2\pi)^{d-1}$ is that of a single eikonal emission, such that $\mathcal{F}^{(1)}(x) = 4 \: C_F \: \delta(x)$, and the functions $\mathcal{F}^{(n)}(x)$ vanish as $(1 - x)^2$ for $x \to 1$. In terms of the light-cone components and $x$, the integration measure reads
\begin{equation}
    \d^d p = \frac{\pi^{1-\epsilon}}{2 \: \Gamma(1-\epsilon)} \left( p^+ p^- \right)^{1-\epsilon} (1-x)^{-\epsilon}\; \d p^+\, \d p^-\, \d x \, .
\end{equation}
Since the reference observable is independent of $x$, the integral in Eq.~\eqref{eq:inclusive} factorises into a light-cone integral and an integral over $x$. Transforming to Laplace space and using $p_T^2 = p^+ p^- (1-x)$, the inclusive soft function can be written as
\begin{align}
    \tilde{s}^{(n)}_\mathrm{inc.}(N) = \frac{e^{\epsilon \gamma_E}}{\Gamma(1-\epsilon)} & \int_0^\infty \d p^+ \, \d p^- \, \big( p^+ p^- \big)^{-1-n\epsilon} \exp \bigg({-}\frac{N}{Q} \, \frac{p^+ p^-}{p^+ + p^-} \bigg) \notag \\[4pt]
    \times & \int_0^1 \d x \, (1-x)^{-2-n\epsilon} \, \mathcal{F}^{(n)}(x) \, .
\end{align}
The light-cone integral can be readily solved with the change of variables $p^+ = t \: z$ and $p^- = t \: (1-z)$, giving
\begin{align}
    \int_0^1 \d z \, \big[ z \: (1 - z) \big]^{-1 - n \epsilon} \int_0^\infty \d t \, t^{-1 - 2 n \epsilon} \, e^{- N t \. z \: (1 - z) / Q} = \left( \frac{N}{Q} \right)^{2 n \epsilon} \frac{\Gamma(-2 n \epsilon) \, \Gamma^2(n \epsilon)}{\Gamma(2 n \epsilon)} \, .
\end{align}
The functions $\mathcal{F}^{(n)}(x)$ consist of a term proportional to $\delta(x)$, plus distributions $[\ln^k(x)/x]_+$, and regular terms given by harmonic polylogarithms of argument $x$. The remaining integral over $x$ is therefore finite and can be performed order by order in $\epsilon$ in terms of multiple polylogarithms, for which we use the package \texttt{PolyLogTools}~\cite{Duhr:2019tlz}. The result is expressed in terms of multiple zeta values of weight up to six. Since the prefactor from the integration over $p^+$ and $p^-$ has a double pole in $\epsilon$, the integral over $x$ is required through $\mathcal{O}(\epsilon^2)$ at three loops and, due to the renormalisation of the coupling, through $\mathcal{O}(\epsilon^3)$ at two loops. After coupling renormalisation, the remaining poles of the inclusive piece are removed by the renormalisation factor $Z_S$, and we have verified that they reproduce the cusp and soft anomalous dimensions through three loops. The inclusive part of the three-loop web constant reads
\begin{align}
    \tilde{s}^{(3)}_\mathrm{0,\,inc.} &= \left( \frac{1024}{6561} + \frac{32}{81} \: \zeta_2 - \frac{26560}{243} \: \zeta_3 - \frac{208}{27} \: \zeta_4 \right) \: C_F \: T_F^2 \: n_f^2 \notag \\[3pt]
    &\, + \left( \frac{42727}{243} + \frac{110}{9} \: \zeta_2 - \frac{496}{81} \: \zeta_3 - \frac{304}{9} \: \zeta_4 - \frac{448}{9} \: \zeta_5 - \frac{32}{3} \: \zeta_2 \: \zeta_3 \right) \: C_F^2 \: T_F \: n_f \notag \\[3pt]
    &\, + \left( \frac{825530}{6561} - \frac{5276}{729} \: \zeta_2 + \frac{53056}{81} \: \zeta_3 - \frac{1856}{27} \: \zeta_4 + \frac{32}{3} \: \zeta_5 - \frac{752}{9} \: \zeta_2 \: \zeta_3 \right) \: C_A \: C_F \: T_F \: n_f \notag \\[3pt]
    &\, + \biggl( {-}\frac{5211949}{13122} + \frac{20371}{729} \: \zeta_2 - \frac{169268}{243} \: \zeta_3 + \frac{9527}{27} \: \zeta_4 + \frac{968}{9} \: \zeta_5 \notag \\[3pt]
    &\, \hspace{19pt} + \frac{2332}{9} \: \zeta_2 \: \zeta_3 - \frac{8506}{27} \: \zeta_6 - \frac{1072}{9} \: \zeta_3^2 \biggr) \: C_A^2 \: C_F 
    \, .
\end{align}
We now turn to the correction term $\Delta \tilde{s}^{(3)}$. Using Eqs.~\eqref{eq:tilde_sn} and~\eqref{eq:decomposition_tsn}, we obtain
\begin{align}\label{eq:deltas3}
    \Delta \tilde{s}^{(3)} &= \int [\d k_1]\,[\d k_2]\,[\d k_3]\,
    {\cal M}_s^{(0)}(k_1,k_2,k_3)
    \left(e^{-N \tau_C(k_1,k_2,k_3)} - e^{-N\tau_C(k_1+k_2+k_3)}\right)
    \notag\\
    &\quad + \int [\d k_1]\,[\d k_2]\,
    {\cal M}_s^{(1)}(k_1,k_2)
    \left(e^{-N \tau_C(k_1,k_2)} - e^{-N \tau_C(k_1+k_2)}\right)
    \notag\\[6pt]
    &\equiv \Delta \tilde{s}^{(3,R)} + \Delta \tilde{s}^{(3,V)}
    \,,
\end{align}
where the one-emission phase-space measure is
\begin{equation}
    [\d k]
    = \frac{\d^d k}{(2\pi)^{d-1}}\,
      \delta(k^2)\,\Theta(k^0)\,.
\end{equation}
A single soft emission does not contribute, since for one massless parton the full and inclusive observables coincide, and the difference of the Laplace weights vanishes identically.
Although $\Delta \tilde{s}^{(3)}$ is finite, the real and virtual contributions are individually divergent.
The virtual term $\Delta \tilde{s}^{(3,V)}$ contains explicit poles in the dimensional regulator through ${\cal M}_s^{(1)}(k_1,k_2)$, whereas the real term $\Delta \tilde{s}^{(3,R)}$ develops poles upon integration over phase space.
The latter arise from singly unresolved configurations, in which one parton becomes soft or collinear to one of the other two.
The cancellation of these soft and collinear singularities therefore follows the same pattern as in a standard NLO calculation.
This allows us to organise the calculation efficiently using a suitable NLO-like local subtraction scheme.

This structure has been explicitly demonstrated in the calculations of the three-loop rapidity anomalous dimension in Ref.~\cite{Abreu:2026oxj} and the three-loop 0-jettiness soft function in Ref.~\cite{n3lo0jetpaper}.
We follow the approach developed in the latter work and adapt its numerical implementation to the observable $\tau_C$.
Below, we outline the construction and refer to Ref.~\cite{n3lo0jetpaper} for details.

For the real contribution $\Delta \tilde{s}^{(3,R)}$, we partition the phase space into sectors to disentangle the collinear singularities associated with different pairs $\{i,j\}$.
In each sector, we subtract a local counterterm that reproduces the singular behaviour of the real-emission integrand in the corresponding unresolved limits.
The resulting subtracted contribution reads
\begin{align}\label{eq:rrr-sub}
    \Delta \tilde{s}^{(3,R)}
    - \!\!\!\sum_{\{ij\}\in\Sigma}
      \Delta \tilde{s}_{\{ij\}}^{(3,c.t.)}
    &=
    \sum_{\{ij\}\in\Sigma}
    \int [\d k_1]\,[\d k_2]\,[\d k_3]\,
    {\cal M}_{s}^{(0)}(k_1,k_2,k_3)
    \notag\\
    &\quad\times \sigma_{ij}
    \left(e^{-N \tau_C(k_1,k_2,k_3)}
    - e^{-N \tau_C(k_i+k_j,k_l)}\right) ,
\end{align}
where $\sigma_{ij}$ are the sector partition functions defined in Sec.~3 of Ref.~\cite{n3lo0jetpaper}.
The subtracted integral on the right-hand side is finite and can therefore be evaluated directly in four dimensions using standard Monte Carlo techniques.

The counterterm contributions are evaluated numerically using sector decomposition.
To this end, we factorise the three-emission phase space into a reduced two-emission phase space and a $1\to 2$ splitting phase space,
\begin{equation}
    [\d k_1]\,[\d k_2]\,[\d k_3]
    = \d\Phi_{\rm red}\,\d\Phi_{\rm split}\,.
\end{equation}
The variables parametrising $\d\Phi_{\rm split}$ are chosen such that the singularities are mapped onto the boundaries of the unit hypercube.
The singular factors arising from the combination of the $d$-dimensional phase-space measure and the leading singular behaviour of the squared matrix element are treated by systematically applying the distributional expansion
\begin{equation}
    \label{eqn:plus-dist-exp}
    X^{-1-n\epsilon}
    = -\frac{\delta(X)}{n\epsilon}
      + \sum_{k=0}^{\infty}
        \frac{(-n\epsilon)^k}{k!}\,\mathcal L_k(X)\,,
\end{equation}
where the action of $\mathcal L_k$ on a smooth test function $f$ is defined by
\begin{equation}
    \int_0^1 \d X\,\mathcal L_k(X)\,f(X)
    \equiv
    \int_0^1 \d X\,\frac{\ln^k X}{X}\,
    \bigl[f(X)-f(0)\bigr]\,.
\end{equation}
We then integrate over a common dimensionful scale $\lambda$, chosen here as the transverse momentum $k_T$ of the spectator parton.
Expressing the counterterm and virtual contributions in a common parametrisation of the remaining reduced phase space, we obtain
\begin{align}
    \Delta\tilde{s}^{(3,V)}
    + \sum_{\{ij\}\in\Sigma}
      \Delta\tilde{s}_{\{ij\}}^{(3,c.t.)}
    &=
    \int \d\Phi_{\rm red}\,
    \big\{
        \mathcal H_\epsilon\,\mathcal G_6
        + \mathcal U_\epsilon
          \,[\mathcal G_4-\mathcal G_6 ]
    \big\},
    \label{eq:combined-counterterm-virtual}
    \\
    \mathcal H_\epsilon
    &\equiv
    \mathcal V_\epsilon^{\rm bare}
    + \mathcal U_\epsilon
    + \sum_{\{ij\}\in\Sigma}
      \mathcal I_{\{ij\},\epsilon}\,.
    \label{eq:observable-independent-kernel}
\end{align}
Here and below, $\d\Phi_{\rm red}$ denotes the measure over the reduced variables remaining after the integration over $\lambda$.
The kernel $\mathcal V_\epsilon^{\rm bare}$ represents the bare virtual contribution, $\mathcal U_\epsilon$ is its UV renormalisation counterterm, and $\mathcal I_{\{ij\},\epsilon}$ denotes the local counterterm in sector $\{ij\}$ integrated over the splitting variables.
In the combination $\mathcal H_\epsilon$, the poles in $\epsilon$ cancel locally in the reduced phase space, so that $\mathcal H_\epsilon=\mathcal H_0+\mathcal O(\epsilon)$.

The factors $\mathcal G_n$ arise from integrating the difference of Laplace weights over the common scale:
\begin{align}
    \mathcal G_n(\epsilon)
    &\equiv
    \int_0^\infty \frac{\d\lambda}{\lambda}
    \left(\frac{\mu}{\lambda}\right)^{n\epsilon}
    \left(
        e^{-\frac{N\lambda}{Q}\hat{\tau}_C(\hat{k}_1,\hat{k}_2)}
        - e^{-\frac{N\lambda}{Q}\hat{\tau}_C(\hat{k}_1+\hat{k}_2)}
    \right)
    \notag\\[6pt]
    &=
    \frac{\Gamma(1-n\epsilon)}{n\epsilon}
    \left(\frac{\mu N}{Q}\right)^{n\epsilon}
    \left[
        \hat{\tau}_C^{n\epsilon}(\hat{k}_1+\hat{k}_2)
        - \hat{\tau}_C^{n\epsilon}(\hat{k}_1,\hat{k}_2)
    \right],
    \label{eq:complete-scale-weight}
\end{align}
where $\hat{k}_i=k_i/\lambda$ denotes a rescaled momentum and $\hat{\tau}_C$ is the corresponding scale-stripped observable.
The second term in Eq.~\eqref{eq:combined-counterterm-virtual} accounts for the different scale dependence of the UV counterterm $\mathcal U_\epsilon$, which carries a factor $(\mu/k_T)^{4\epsilon}$ rather than $(\mu/k_T)^{6\epsilon}$.

Choosing the canonical scale $\mu=e^{-\gamma_E}Q/N$, we obtain
\begin{equation}
    \mathcal G_n
    =
    L_1
    + \frac{n\epsilon}{2}L_2
    + n^2\epsilon^2
      \left(
          \frac{L_3}{6}
          + \frac{\zeta_2}{2}L_1
      \right)
    + \mathcal O(\epsilon^3)\,,
\end{equation}
where
\begin{equation}
    L_m
    \equiv
    \ln^m\!\bigl[\hat{\tau}_C(\hat{k}_1+\hat{k}_2)\bigr]
    -
    \ln^m\!\bigl[\hat{\tau}_C(\hat{k}_1,\hat{k}_2)\bigr]\,.
\end{equation}
It follows that
\begin{equation}
    \mathcal G_4-\mathcal G_6
    = -\epsilon L_2+\mathcal O(\epsilon^2)\,.
\end{equation}
Since the UV counterterm has only a simple pole,
$\mathcal U_\epsilon=\mathcal U_{-1}/\epsilon+\mathcal O(\epsilon^0)$,
the second term in Eq.~\eqref{eq:combined-counterterm-virtual} has the finite limit $-\mathcal U_{-1}L_2$.
Using the reduced phase-space parametrisation of Ref.~\cite{n3lo0jetpaper}, we therefore obtain, in the limit $\epsilon\to0$,
\begin{align}
    \Delta\tilde{s}^{(3,V)}
    + \sum_{\{ij\}\in\Sigma}
      \Delta\tilde{s}_{\{ij\}}^{(3,c.t.)}
    &=
    \int \d x\,\d w\,\frac{\d\rho}{\rho}\,\d\phi\,
    \left[
        \mathcal H_0 L_1
        - \mathcal U_{-1}L_2
    \right].
    \label{eq:finite-counterterm-virtual}
\end{align}
To describe the reduced kinematics, we introduce
\begin{equation}
    \zeta=\frac{x}{1-x},
    \qquad
    \eta=\frac{w}{1-w},
    \qquad 0<x,w<1\,.
\end{equation}
The rescaled light-cone components can then be written as
\begin{equation}
    (\hat{k}_1^+,\hat{k}_1^-)
    =\left(\sqrt{\rho},\frac{1}{\sqrt{\rho}}\right),
    \qquad
    (\hat{k}_2^+,\hat{k}_2^-)
    =\left(\zeta\sqrt{\rho},\frac{\eta}{\sqrt{\rho}}\right).
\end{equation}
In this parametrisation, the scale-stripped observables read
\begin{align}
    \hat{\tau}_C(\hat{k}_1,\hat{k}_2)
    &=
    \sqrt{\rho}\left[
        \frac{1}{1+\rho}
        +\frac{\zeta\eta}{\zeta\rho+\eta}
    \right] ,
    \notag\\[6pt]
    \hat{\tau}_C(\hat{k}_1+\hat{k}_2)
    &=
    \sqrt{\rho}\,
    \frac{(1+\zeta)(1+\eta)}
         {(1+\zeta)\rho+1+\eta} \, .
    \label{eq:cparameter-reduced-measurements}
\end{align}
Both expressions are independent of the relative azimuth $\phi$.
Since the reduced kernels $\mathcal H_0$ and $\mathcal U_{-1}$ are independent of $\rho$, the integration over this variable can be performed analytically.
To express the results compactly, we define
\begin{equation}
    \delta=x-w \, ,
    \qquad
    \ell=\ln\frac{x}{w} \, ,
    \qquad
    \bar\ell=\ln\frac{1-w}{1-x} \, ,
\end{equation}
and
\begin{align}
    r_1&=-\frac{\delta}{w(1-x)} \, ,
    &r_2&=\frac{\delta}{1-w} \, ,
    &r_3&=-\frac{\delta}{1-x} \, ,
    \notag\\[4pt]
    r_4&=\frac{\delta}{x(1-w)} \, ,
    &r_5&=\frac{\delta}{x} \, ,
    &r_6&=-\frac{\delta}{w} \, .
\end{align}
The required logarithmic moments are then
\begin{align}
    J_1(x,w)
    &\equiv
    \int_0^\infty \frac{\d\rho}{\rho}
    \left\{
        \ln \bigl[\hat{\tau}_C(\hat{k}_1+\hat{k}_2)\bigr]
        - \ln \bigl[\hat{\tau}_C(\hat{k}_1,\hat{k}_2)\bigr]
    \right\} \\[2pt]
    &=
    \ell\,\bar\ell
    =
    \ln\frac{x}{w}\ln\frac{1-w}{1-x} \, ,
    \notag\\[6pt]
    J_2(x,w)
    &\equiv
    \int_0^\infty \frac{\d\rho}{\rho}
    \left\{
        \ln^2 \bigl[\hat{\tau}_C(\hat{k}_1+\hat{k}_2)\bigr]
        - \ln^2 \bigl[\hat{\tau}_C(\hat{k}_1,\hat{k}_2)\bigr]
    \right\} \\[2pt]
    &=
    -\ell\,\bar\ell\,\ln \bigl[(1-x)(1-w)\bigr] -(\ell+\bar\ell) \:
    \bigl[
        \operatorname{Li}_2(r_1)
        -\operatorname{Li}_2(r_4)
    \bigr]
    \notag\\[2pt]
    &\quad
    -\bar\ell \,
    \bigl[
        \operatorname{Li}_2(r_2)
        -\operatorname{Li}_2(r_3)
    \bigr]
    +\ell \,
    \bigl[
        \operatorname{Li}_2(r_6)
        -\operatorname{Li}_2(r_5)
    \bigr]
    \notag\\[2pt]
    &\quad
    +4\bigl[
        \operatorname{Li}_3(r_1)
        +\operatorname{Li}_3(r_4)
        -\operatorname{Li}_3(r_2)
        -\operatorname{Li}_3(r_3)
        -\operatorname{Li}_3(r_5)
        -\operatorname{Li}_3(r_6)
    \bigr] \, .
    \label{eq:rho-logarithmic-moments}
\end{align}
All polylogarithms are real for $0<x,w<1$.
These expressions are valid for either ordering of $x$ and $w$ and satisfy $J_1(x,x)=J_2(x,x)=0$.

The remaining finite integrals are evaluated using standard Monte Carlo methods.
Decomposing the correction term into its maximally non-Abelian colour structures, we obtain
\begin{align}\label{eq:deltas_num_vals}
    \Delta\tilde{s}^{(3)}
    ={}&
    113.4(1.0)\,C_F\,C_A^2
    - 220.18(5)\,C_F\,C_A\,T_F\,n_f
    \notag\\[2pt]
    &+
    55.758(14)\,C_F^2\,T_F\,n_f
    - 4.2776(2)\,C_F\,T_F^2\,n_f^2\,.
\end{align}
Adding the inclusive part, the three-loop web constant for $n_f = 5$ is $\tilde{s}^{(3)}_0 = -2811(12)$, of which the correction term contributes $\Delta\tilde{s}^{(3)} = -629(12)$, and the constant of the soft function $\widetilde{S}^{(3)}_0 = -2449(12)$. The uncertainty in the soft function is adequate for the phenomenological application to the resummation of the C-parameter presented in Sec.~\ref{sec:matching}. Numerical refinement can be easily achieved with longer run times.
With the three-loop soft function determined, we can evaluate the C-parameter distribution in Eq.~\eqref{eq:cumulant_laplace} at N$^4$LL accuracy.

%% file: Sections/4-resummation.tex
In this section, we discuss the evaluation of Eq.~\eqref{eq:cumulant_laplace} up to N$^4$LL. We consider three different approaches that reflect the genuine higher-order ambiguity in defining a resummed prediction. These differ in how the canonical scales $\mu_S$ and $\mu_J$ are set and how the inverse Laplace transform is performed. Concretely, we study the following prescriptions:
\begin{itemize}
    \item We set the scales in Laplace space as $\mu_S = Q \frac{N_0}{N}$ and $\mu_J = Q \sqrt{\frac{N_0}{N}}$ and perform the inverse Laplace transform numerically using the Minimal Prescription (MP scheme)~\cite{Catani:1996yz} to avoid the Landau singularity. 
    \item We set the scales in Laplace space as $\mu_S = Q \frac{N_0}{N}$ and $\mu_J = Q \sqrt{\frac{N_0}{N}}$ and perform the inverse Laplace transform using the analytic method of Ref.~\cite{Catani:1992ua} (CTTW scheme).
    \item We set the scales in $\tau_C$ space as $\mu_S = Q \: \tau_C$ and $\mu_J = Q \: \sqrt{\tau_C}$ and perform the inverse Laplace transform analytically as done in Ref.~\cite{Hoang:2014wka} (SCET scheme).
\end{itemize}

We will then compare the three approaches to assess their differences and quantify the corresponding perturbative uncertainties.
By performing the resummation of the C-parameter in both spaces we can check that the results agree to the claimed logarithmic accuracy. We can also test whether the theoretical uncertainties in both cases are sufficient to at least cover the discrepancies which arise due to the choice of resummation space. 

\subsection{Scale setting in Laplace space}
\label{sec:Laplace}
In Eq.~\eqref{eq:cumulant_laplace}, we set the characteristic scales in Laplace space to
\begin{equation}
    \mu_S = \frac{N_0}{N} Q \, , \qquad \mu_J = \sqrt{\frac{N_0}{N}} \: Q \, ,\quad \mu_H = \mu = Q\,.
\end{equation}
The cumulant cross section in Eq.~\eqref{eq:cumulant_laplace} takes the form
\begin{equation}
    \Sigma(\tau_C) = \frac{H(Q, \mu)}{2\pi i} \int_\mathcal{C} \frac{\d N}{N} \, e^{N \tau_C} \, U_J^2(\mu_J, \mu) \, U_S(\mu_S, \mu) \, \widetilde{J}^2(\mu_J) \, \widetilde{S} (\mu_S) \, .
    \label{eq:cumulant_laplace_resum}
\end{equation}
Following Refs.~\cite{Catani:1992ua,Monni:2011gb}, it can be recast in exponentiated form as
\begin{equation} \label{eq: cumulant N-integral}
    \Sigma(\tau_C) = \frac{K(\alpha_s)}{2\pi i} \int_\mathcal{C} \frac{\d N}{N} \, e^{N \tau_C} \, e^{\mathcal{F}(\alpha_s, L)} \, ,
\end{equation}
where we have chosen the common scale $\mu = Q$, and all running couplings in the boundary terms and evolution kernels are re-expanded in $\alpha_s(Q) \equiv \alpha_s$. Furthermore, $K(\alpha_s)$ is a fixed-order prefactor collecting the non-logarithmic matching corrections from the hard, jet and soft functions,
\begin{equation}
    K(\alpha_s) = 1 + \sum_{n=1}^\infty \bigg( \frac{\alpha_s}{4\pi} \bigg)^n K^{(n)} \, ,
\end{equation}
and the logarithmically enhanced terms are collected in the exponent
\begin{equation}
    \mathcal{F}(\alpha_s, L) = L f_1(\lambda) + f_2(\lambda) + \frac{\alpha_s}{4\pi} f_3(\lambda) + \bigg( \frac{\alpha_s}{4\pi} \bigg)^2 f_4(\lambda) + \bigg( \frac{\alpha_s}{4\pi} \bigg)^3 f_5(\lambda) + \mathcal{O}(\alpha_s^4 (\alpha_s L)^n) \, ,
\end{equation}
where
\begin{equation}
    L = \ln N \, , \qquad \lambda = \frac{\beta_0}{4\pi} \: \alpha_s L \, .
\end{equation}
The functions $f_i(\lambda)$ resum towers of logarithms generated by the hierarchy between the hard, jet and soft scales. In Laplace space these logarithms become large for $N \to \infty$, corresponding to the dijet limit $\tau_C \to 0$ in momentum space. The function $f_1(\lambda)$ captures all the leading-logarithmic (LL) contributions $\alpha_s^n L^{n+1}$, $f_2(\lambda)$ provides the next-to-leading-logarithmic (NLL) approximation resumming $\alpha_s^n L^n$, and so on. Specifically, the first two functions read
\begin{align}
  f_1(\lambda) &= \frac{\Gamma_\mathrm{cusp}^{(0)}}{\beta_0 \: \lambda} \: \Big[ 2 \: (1 - \lambda) \ln (1 - \lambda) - (1 - 2 \lambda) \ln (1 - 2 \lambda) \Big] \, , \\[8pt]
  f_2(\lambda) &= \frac{\Gamma_\mathrm{cusp}^{(1)}}{\beta_0^2} \: \Big[ \ln (1 - 2 \lambda) - 2 \ln (1 - \lambda) \Big] + \frac{2 \: \Gamma_\mathrm{cusp}^{(0)} \: \gamma_E}{\beta_0} \: \Big[ \ln (1 - 2 \lambda) - \ln (1 - \lambda) \Big] \\[2pt]
  &\, + \frac{\Gamma_\mathrm{cusp}^{(0)} \: \beta_1}{\beta_0^3} \: \Big[ 2 \ln (1 - \lambda) + \ln^2 (1 - \lambda) - \ln (1 - 2 \lambda) - \frac{1}{2} \ln^2 (1 - 2 \lambda) \Big] - \frac{\gamma_J^{(0)}}{\beta_0} \ln (1 - \lambda) \, . \notag
\end{align}
Including all terms through $f_5(\lambda)$ is required to achieve N$^4$LL accuracy. The resummation functions satisfy $f_i(0) = 0$ and their explicit expressions, as well as those of the constants $K^{(n)}$, are given in the ancillary file \texttt{Cparameter-N4LL.m}.


The inverse Laplace transform can be performed in different ways. Here we adopt two different schemes, and invert it either numerically, by integrating along the Bromwich contour in the Minimal Prescription~\cite{Catani:1996yz} (MP scheme), or analytically in the spirit of Refs.~\cite{Catani:1992ua,Monni:2011gb} (CTTW scheme). In the latter case, the inversion can be carried out in closed form at the price of neglecting terms beyond N$^4$LL accuracy, as we now describe. We change variables to $x = N \tau_C \sim \mathcal{O}(1)$, such that
\begin{equation}
    L = \ln x + \ell \, , \qquad \ell = \ln \frac{1}{\tau_C} \, , \qquad \lambda_\tau = \frac{\beta_0}{4\pi} \alpha_s \ell \, ,
\end{equation}
and the cumulant becomes
\begin{equation} \label{eq: cumulant x-integral}
    \Sigma(\tau_C) = \frac{K(\alpha_s)}{2 \pi i} \int_\mathcal{C} \frac{\d x}{x} \, e^{x} \, e^{\mathcal{F}(\alpha_s, \ln x + \ell)} \, .
\end{equation}
Since the integrand is dominated by $x \sim \mathcal{O}(1)$, the large logarithm resides in $\ell$, and we may Taylor expand the exponent around $\ln x = 0$,
\begin{equation}
    \mathcal{F}(\alpha_s, \ln x + \ell) = \sum_{k=0}^\infty \frac{1}{k!} \, \mathcal{F}_k \ln^k x \, , \qquad \mathcal{F}_k \equiv \frac{\partial^k}{\partial \ell^k} \mathcal{F}(\alpha_s, \ell) \, .
\end{equation}
The cumulant then takes the form
\begin{equation}
    \Sigma(\tau_C) = \frac{K(\alpha_s) \, e^{\mathcal{F}_0}}{2 \pi i} \int_\mathcal{C} \frac{\d x}{x} \, e^{x + \mathcal{F}_1 \ln x} \, e^{\Delta \mathcal{F}} \, , \qquad \Delta \mathcal{F} \equiv \sum_{k=2}^\infty \frac{1}{k!} \, \mathcal{F}_k \ln^k x \, .
\end{equation}
The derivatives $\mathcal{F}_k$ are not all of the same order in the logarithmic counting. Since
\begin{equation}
    \frac{\d\lambda_\tau}{\d\ell} = \frac{\beta_0}{4\pi} \alpha_s \, ,
\end{equation}
each derivative with respect to $\ell$ costs one power of $\alpha_s$, so that $\mathcal{F}_k \sim \alpha_s^{k-1}$ for $k \geq 1$. Explicitly, up to N$^4$LL,
\begin{align}
    \mathcal{F}_0 \, &= \, \ell \, f_1 + f_2 + \frac{\alpha_s}{4\pi} f_3 + \bigg( \frac{\alpha_s}{4\pi} \bigg)^2 f_4 + \bigg( \frac{\alpha_s}{4\pi} \bigg)^3 f_5 + \mathcal{O}(\alpha_s^4 (\alpha_s \ell)^n) \, , \notag \\[6pt]
    \mathcal{F}_1 \, &= \, f_1 + \lambda_\tau f_1' + \frac{\alpha_s}{4\pi} \beta_0 \, f_2' + \bigg( \frac{\alpha_s}{4\pi} \bigg)^2 \beta_0 \, f_3' + \bigg( \frac{\alpha_s}{4\pi} \bigg)^3 \beta_0 \, f_4' + \mathcal{O}(\alpha_s^4 (\alpha_s \ell)^n) \, , \notag \\[6pt]
    \mathcal{F}_2 \, &= \, \frac{\alpha_s}{4\pi} \beta_0 \Big[ 2 f_1' + \lambda_\tau f_1'' \Big] + \bigg( \frac{\alpha_s}{4\pi} \bigg)^2 \beta_0^2 \, f_2'' + \bigg( \frac{\alpha_s}{4\pi} \bigg)^3 \beta_0^2 \, f_3'' + \mathcal{O}(\alpha_s^4 (\alpha_s \ell)^n) \, , \notag \\[6pt]
    \mathcal{F}_3 \, &= \, \bigg( \frac{\alpha_s}{4\pi} \bigg)^2 \beta_0^2 \Big[ 3 f_1'' +  \lambda_\tau f_1''' \Big] + \bigg( \frac{\alpha_s}{4\pi} \bigg)^3 \beta_0^3 \, f_2''' + \mathcal{O}(\alpha_s^4 (\alpha_s \ell)^n) \, , \notag \\[6pt]
    \mathcal{F}_4 \, &= \, \bigg( \frac{\alpha_s}{4\pi} \bigg)^3 \beta_0^3 \Big[ 4 f_1'''  +  \lambda_\tau f_1''''  \Big] + \mathcal{O}(\alpha_s^4 (\alpha_s \ell)^n) \, ,
\end{align}
where all $f_k$ functions and their derivatives are evaluated at $\lambda_\tau$. We now expand the exponential $e^{\Delta \mathcal{F}}$ and drop all terms of order $\mathcal{O}(\alpha_s^4 (\alpha_s \ell)^n)$. Using the counting $\mathcal{F}_k \sim \alpha_s^{k-1}$, we obtain
\begin{equation}
    e^{\Delta \mathcal{F}} = 1 + \frac{\mathcal{F}_2}{2} \ln^2 x + \frac{\mathcal{F}_3}{6} \ln^3 x + \bigg( \frac{\mathcal{F}_2^2}{8} + \frac{\mathcal{F}_4}{24} \bigg) \ln^4 x + \frac{\mathcal{F}_2 \mathcal{F}_3}{12} \ln^5 x + \frac{\mathcal{F}_2^3}{48} \ln^6 x 
    \, .
\end{equation}
Each term is a power of $\ln x$ multiplying $e^{x + \mathcal{F}_1 \ln x}$, and the contour integral can be performed in closed form using the master integral
\begin{equation}
    \frac{1}{2\pi i} \int_\mathcal{C} \frac{\d x}{x} \, e^{x + \mathcal{F}_1 \ln x} \ln^k x \, = \, \frac{\d^k}{\d \mathcal{F}_1^k} \frac{1}{2\pi i} \int_\mathcal{C} \frac{\d x}{x} \, e^{x + \mathcal{F}_1 \ln x} \, = \, \frac{\d^k}{\d \mathcal{F}_1^k} \frac{1}{\Gamma(1-\mathcal{F}_1)} \, .
\end{equation}
Thus the cumulant in the CTTW scheme can be written as
\begin{align}\label{eq:CTTW-cumulant}
    \Sigma_\mathrm{CTTW}(\tau_C) = K(\alpha_s) \, e^{\mathcal{F}_0} \bigg\{ 1 &+ \frac{\mathcal{F}_2}{2} \, \partial^2 + \frac{\mathcal{F}_3}{6} \, \partial^3 \notag \\
    &+ \bigg( \frac{\mathcal{F}_2^2}{8} + \frac{\mathcal{F}_4}{24} \bigg) \partial^4 + \frac{\mathcal{F}_2 \mathcal{F}_3}{12} \, \partial^5 + \frac{\mathcal{F}_2^3}{48} \, \partial^6 \bigg\} \, \frac{1}{\Gamma(1 - \mathcal{F}_1)} \, ,
\end{align}
where $\partial^n$ stands for the $n$-th derivative with respect to $\mathcal{F}_1$, and all $\mathcal{F}_n$ are evaluated at $\ell = \ln (1/\tau_C)$.

Alternatively, the inverse Laplace transform can be carried out numerically directly at the level of Eq.~\eqref{eq: cumulant N-integral}. For a Bromwich contour, $\mathcal{C}$ would have to lie to the right of all singularities of the integrand. This is not possible here, since the resummed exponent has Landau singularities at $\lambda_{1/2} = 1/2$ and $\lambda_1 = 1$, whose branch cuts extend along the positive real axis from
\begin{equation}
    N_{1/2} = \exp \bigg( \frac{2\pi}{\beta_0 \: \alpha_s} \bigg) \approx 10^3 \, , \qquad N_1 = \exp \bigg( \frac{4\pi}{\beta_0 \: \alpha_s} \bigg) \approx 10^6 \, ,
\end{equation}
for $\alpha_s = 0.118$ and $n_f = 5$. The Minimal Prescription of Ref.~\cite{Catani:1996yz} defines the inverse transform by a contour that crosses the real axis to the right of the origin $N=0$, but to the left of the Landau singularities. After substituting $x = N \tau_C$, the integrand reads
\begin{equation}
    \Phi(x) = \frac{K(\alpha_s)}{x} \, e^x \, e^{\mathcal{F}(\alpha_s, \ln x + \ln (1/\tau_C))} \, .
\end{equation}
We may further deform the contour $\mathcal{C}$ into two straight rays tilted into the left half-plane, $x_\pm(t) = c + (\pm i - \kappa) \, t$ with $t \in [0, \infty)$. They cross the real axis at $0 < c < N_{1/2} \, \tau_C$, and $\kappa$ is a real positive constant. Along these rays the factor $e^x$ damps the integrand exponentially. Since $\Phi(x^*) = \Phi(x)^*$, the two rays combine into a single real integral of the form
\begin{equation}
    \Sigma_\mathrm{MP}(\tau_C) = \frac{1}{\pi} \int_0^\infty \d t \, \Big[ \mathrm{Re} \, \Phi(x_+(t)) - \kappa \, \mathrm{Im} \, \Phi(x_+(t)) \Big] \, .
\end{equation}
This integral can be evaluated by standard numerical methods, and we refer to the inverse Laplace transform obtained in this way as the MP scheme.

\subsection{Scale setting in direct ($\tau_C$) space}
\label{sec:direct_space}
Instead of working in Laplace space, we may perform the resummation directly in $\tau_C$ space (SCET scheme). 
We largely follow the method used for the N$^3$LL resummation of the C-parameter in Ref.~\cite{Hoang:2014wka}. Here we give a concise review of that method, bringing the notation and conventions in line with the Laplace-space resummation described above.
In direct space, while the evolution of the hard function remains multiplicative, 
that of the soft and jet functions is given by a convolution with an evolution kernel. It is therefore preferable to evolve the soft and hard functions to the common scale $\mu_J$, rather than evolving the soft and jet functions to a common scale $\mu_H$ as done in the Laplace-space schemes in the previous section.

With this choice in mind, the evolution of the soft function is given by the convolution
\begin{equation}
    S(k,\mu) = E_S(\xi_S, \mu_S, \mu) \int 
    \mathrm{d} k^\prime
    \left[
    \delta(k^\prime)+ 4 \: \mathcal{A}_\Gamma(\mu_S,\mu)\mathcal{L}^{4 \: \mathcal{A}_\Gamma(\mu_S,\mu)}(k^\prime,\xi_S)
    \right]
    S(k-k^\prime,\mu_S) \, .
    \label{eq:S_evolution_direct}
\end{equation}
Following Ref.~\cite{Ligeti:2008ac}, we have split the soft evolution factor into a distributional factor times the function
\begin{equation}
    E_S(\xi_S, \mu_S, \mu) = \exp \Big\{ 4 \: \mathcal{S}(\mu_S, \mu) 
    + \mathcal{A}_{\gamma_S}(\mu_S, \mu) \Big\} \bigg( \frac{\xi_S}{\mu_S} \bigg)^{4 \: \mathcal{A}_\Gamma(\mu_S, \mu)} \frac{\exp[-4 \: \gamma_E \: \mathcal{A}_\Gamma(\mu_S, \mu)]}{\Gamma(1+4 \: \mathcal{A}_\Gamma(\mu_S, \mu))}\,.
\end{equation}
The product in Eq.~\eqref{eq:S_evolution_direct} is independent of the arbitrary scale $\xi_S$.
In this work, we use the standard plus distributions~\cite{Ligeti:2008ac} defined in Appendix~\ref{app:plus_distributions}.
Let us now return to the singular cross section, Eq.~\eqref{eq:xs}. By a suitable change of integration variables, we can re-write this as 
\begin{align}
\begin{split}
    \frac{1}{\sigma_0}\frac{\mathrm{d}\sigma}{\mathrm{d} \tau_C}&=Q 
    \,
    U_H(\mu_H, \mu_J)
    \,
    H(Q,\mu_H)
    \,
    E_S(\xi_S, \mu_S, \mu_J)
    \\
    & \times
    \int_0^{Q \tau_C}
    \mathrm{d} k
     \left[
    \delta(k)+ 4 \: \mathcal{A}_\Gamma(\mu_S,\mu_J)\mathcal{L}^{4 \: \mathcal{A}_\Gamma(\mu_S,\mu_J)}(k,\xi_S)
    \right]P(Q \: \tau_C-k,\mu_S,\mu_J,Q)\,,
    \label{eq:xs_direct_v1}
\end{split}
\end{align}
where the soft evolution kernel acts on the perturbative function
\begin{equation}
    P(k,\mu_S, \mu_J,Q)=\int 
    \mathrm{d} k^\prime \,
    \mathrm{d} s_1 \,
    \mathrm{d} s_2 \,
    \delta\left( k-k^\prime-\frac{s_1+s_2}{Q}\right)
    S_{\mathrm{ren}}(k^\prime,\mu_S)
    J_{\mathrm{ren}}(s_1,\mu_J)
    J_{\mathrm{ren}}(s_2,\mu_J)
    \,,
    \label{eq:P_int}
\end{equation}
which is the convolution of the jet and soft functions, evaluated at their respective natural scales. 
By analogy with Eq.~\eqref{eq:Stilde_expand}, we write the soft function as an expansion in distributions,
\begin{equation}
    S_\mathrm{ren}(k,\mu) = 
    \sum_{n=0}^\infty \bigg( \frac{\alpha_s(\mu)}{4\pi} \bigg)^n 
    S_\mathrm{ren}^{(n)}(k,\mu) \, , 
    \qquad S_\mathrm{ren}^{(n)}(k,\mu) = 
    S^{(n)}_{-1} \delta(k) + 
    \sum_{i=0}^{2n-1} S^{(n)}_i \mathcal{L}_i (k, \mu) \, ,
    \label{eq:S_dist}
\end{equation}
and we likewise expand the jet function 
\begin{equation}
    J_\mathrm{ren}(s,\mu) = 
    \sum_{n=0}^\infty \bigg( \frac{\alpha_s(\mu)}{4\pi} \bigg)^n 
    J_\mathrm{ren}^{(n)}(s,\mu) \, , 
    \qquad J_\mathrm{ren}^{(n)}(s,\mu) = 
    J^{(n)}_{-1} \delta(s) + 
    \sum_{i=0}^{2n-1} J^{(n)}_i \mathcal{L}_i (s, \mu^2) \, .
    \label{eq:J_dist}
\end{equation}
In order to perform the convolutions, the distributions in Eq.~\eqref{eq:S_dist} and Eq.~\eqref{eq:J_dist} must be brought to a common scale, which can be achieved through the rescaling identity~\cite{Ligeti:2008ac},
\begin{equation}
    \rho \, \mathcal{L}_n(\rho \: x) =
    \frac{\ln^{n+1} \rho}{n+1} \, \delta(x)
    +
    \sum_{k=0}^{n}
    \binom{n}{k}
    \ln^k \rho \, \mathcal{L}_{n-k}(x)\,.
\end{equation}
Then one can write Eq.~\eqref{eq:P_int} as an expansion in distributions, in the same manner as Eqs.~\eqref{eq:S_dist} and \eqref{eq:J_dist},
\begin{equation}
    P(k,\mu_S, \mu_J,Q)=P_{-1}(\lambda_S,\lambda_J) \, \delta(k)+\sum_{i=0}^{\infty} P_{i}(\lambda_S,\lambda_J) \mathcal{L}_i(k,\xi_P)\,,
\end{equation}
but where the coefficients now depend logarithmically on the soft and jet rescaling parameters,
\begin{equation}
\lambda_S = \frac{\xi_P}{\mu_S}\,, \qquad  \lambda_J = \frac{Q \, \xi_P}{\mu_J^2}\,,
\end{equation}
with $\xi_P$ an arbitrary scale. In order to perform the convolution in Eq.~\eqref{eq:xs_direct_v1} we must set $\xi_P=\xi_S$. Then the constituent convolutions are given by
\begin{equation}
    \int_0^k \mathrm{d} k^\prime \, \Big[ \delta(k^\prime) + a \, \mathcal{L}^a(k^\prime, \xi) \Big] \, \mathcal{L}_n(k - k^\prime, \xi) = \sum_{j=-1}^{n+1} V_j^n(a) \, \mathcal{L}_j^a(k, \xi) \, ,
\end{equation}
where $\delta(x) \equiv \mathcal{L}_{-1}(x) \equiv \mathcal{L}_{-1}^a(x)$, so that $V_{-1}^{-1}(a) = 1$ and $V_0^{-1}(a) = a$. For $n \geq 0$, the coefficients follow from the generating function (cf. Ref.~\cite{Ligeti:2008ac})
\begin{equation}
    \frac{\Gamma(1 + a) \, \Gamma(1 + b)}{\Gamma(a + b)} = \sum_{m=0}^\infty g_m(a) \, b^m
\end{equation}
as
\begin{equation}
    V_j^n(a) = \frac{n!}{j!} \, g_{n+1-j}(a) \quad (0 \leq j \leq n+1) \, , \qquad V_{-1}^n(a) = n! \sum_{m=0}^{n+1} \frac{(-1)^m}{a^{m+1}} \, g_{n+1-m}(a) \, .
\end{equation}
With $\eta \equiv 4 \: \mathcal{A}_\Gamma(\mu_S, \mu_J)$, the cross section becomes
\begin{align}
\begin{split}
    \frac{1}{\sigma_0}\frac{\mathrm{d}\sigma}{\mathrm{d} \tau_C} &= Q 
    \,
    U_H(\mu_H, \mu_J)
    \,
    H(Q,\mu_H)
    \,
    E_S(\xi_S, \mu_S, \mu_J)
    \\
    & \quad \times \sum_{i=-1}^{\infty}
    \sum_{j=-1}^{i+1}
    V_j^i(\eta) \, 
    \mathcal{L}_j^{\eta}(Q \tau_C,\xi_S) \,
    P_i(\lambda_S,\lambda_J)\,.
    \label{eq:xs_direct_v2}
\end{split}
\end{align}
For the cumulant $\Sigma(\tau_C)$ we need the integrals $\mathcal{I}_{-1}(\eta, y) = 1$ and, for $j \geq 0$,
\begin{equation}
    \mathcal{I}_j(\eta, y) \equiv \int_0^y \mathrm{d} x \, \mathcal{L}_j^\eta(x) = \frac{(-1)^j \, j!}{\eta^{1+j}} \bigg[ y^\eta \sum_{m=0}^{j} \frac{(-\eta \ln y)^m}{m!} - 1 \bigg] \, ,
\end{equation}
whereby we obtain
\begin{align}
    \Sigma_\mathrm{SCET}(\tau_C) &= U_H(\mu_H, \mu_J) \, H(Q, \mu_H) \, E_S(\xi_S, \mu_S, \mu_J) \notag \\[2pt]
    &\quad \times \sum_{i=-1}^{\infty} \sum_{j=-1}^{i+1} V_j^i(\eta) \, P_i(\lambda_S, \lambda_J) \, \mathcal{I}_j \bigg( \eta, \frac{Q \: \tau_C}{\xi_S} \bigg) \, .
\end{align}
Upon expanding the function $P$ to a given fixed order $\alpha_s^n(\mu_J)\sim \alpha_s^n(\mu_S)$, the sum over $i$ must be performed up to $i=2n-1$.
In the following, we will refer to this prediction as the SCET scheme, to distinguish it from the others obtained via a scale setting in Laplace space. 

\subsection{Comparison between resummation schemes and impact of $\Gamma_{\rm cusp}^{(4)}$}
The three resummation prescriptions introduced above are equivalent at the claimed logarithmic accuracy, but differ by terms beyond N$^4$LL. It is therefore useful to compare them both as a validation of the different implementations and as a way of assessing the numerical size of formally subleading contributions.

We denote by $\Sigma_{\rm MP}$ the cumulative distribution obtained from the numerical inverse Laplace transform using the Minimal Prescription, by $\Sigma_{\rm CTTW}$ the result obtained from the analytic inversion of the Laplace-space expression (cf.~Section~\ref{sec:Laplace}), and by $\Sigma_{\rm SCET}$ the direct-space resummation of Section~\ref{sec:direct_space}. The first two prescriptions start from the same Laplace-space resummed result and differ only in the treatment of the inverse transform, whereas the direct-space formulation also corresponds to a different setting of the factorisation scales. Consequently, the three results need not coincide at finite perturbative order, even when all ingredients entering at N$^4$LL are kept consistently.

We first verify explicitly that these differences are indeed beyond the nominal logarithmic accuracy. To this end, following the approach introduced in Ref.~\cite{Dasgupta:2020fwr}, we consider the limit $\alpha_s\to0$ at fixed
\begin{equation}
    \lambda_\tau = \frac{\beta_0}{4\pi}\alpha_s \ln \frac{1}{\tau_C} \, ,
\end{equation}
which keeps the resummed logarithms finite while providing a clean way of organising the expansion in logarithmic accuracy. In this limit, two predictions that agree through N$^4$LL can differ in the logarithm of the cumulant only starting at
\begin{equation}
    \ln \frac{\Sigma_A}{\Sigma_B}
    = \mathcal{O}(\alpha_s^4)
    \qquad
    (\alpha_s\to0\,,\ \lambda_\tau\ {\rm fixed})\,.
\end{equation}
Accordingly, the quantity
\begin{equation}
    \frac{1}{\alpha_s^4}
    \ln\frac{\Sigma_A}{\Sigma_B}
    \label{eq:resummation_accuracy_test}
\end{equation}
must approach a finite function of $\lambda_\tau$ as $\alpha_s\to0$ if the two implementations are equivalent at N$^4$LL.

\begin{figure}[h]
    \centering
    \includegraphics[width=\linewidth]{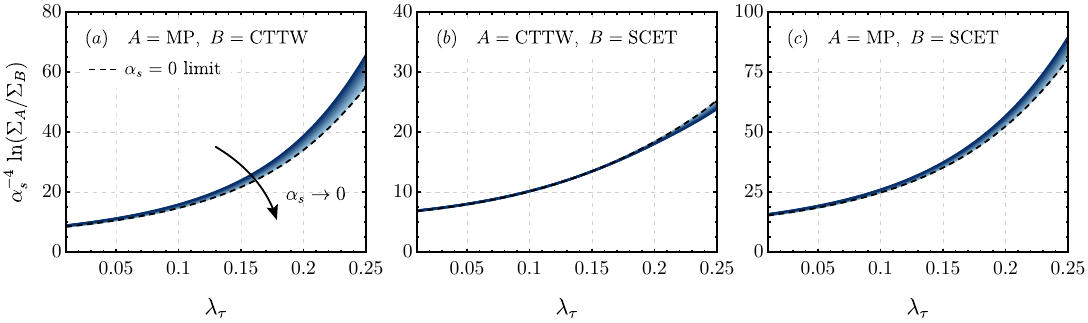}
    \caption{Logarithmic accuracy check of the three different N$^4$LL resummation implementations. Shown is $\alpha_s^{-4} \ln(\Sigma_A/\Sigma_B)$ for (a) the Minimal Prescription (MP) versus the CTTW inversion of the Laplace-space result, (b) the CTTW inversion versus the direct-space resummation (SCET), and (c) the MP inversion versus the SCET result. The solid curves correspond to ten values of $\alpha_s$ between $5 \times 10^{-4}$ and $10^{-2}$, with darker colours for larger $\alpha_s$. The dashed curves show the $\alpha_s \to 0$ limit at fixed $\lambda_\tau$, obtained at each $\lambda_\tau$ from a cubic polynomial fit in $\alpha_s$. A finite limit shows that the two implementations differ only at $\mathcal{O}(\alpha_s^4)$ at fixed $\lambda_\tau$, i.e.\ that they agree to N$^4$LL accuracy; the dashed curves are therefore the N$^5$LL differences between the schemes.}
  \label{fig:log-accuracy-k4}
\end{figure}

The result of this test is shown in Figure~\ref{fig:log-accuracy-k4}.
We compare pairwise the Minimal Prescription and analytic Laplace-space results (MP vs CTTW), the analytic Laplace-space and direct-space results  (CTTW vs SCET), and the Minimal-Prescription and direct-space results (MP vs SCET). For each value of $\lambda_\tau$, we evaluate Eq.~\eqref{eq:resummation_accuracy_test} for several values of
the strong coupling and extrapolate to $\alpha_s=0$. In all three cases the scaled difference approaches a finite limit. This confirms numerically that the three formulations reproduce the same logarithmic towers through N$^4$LL, and that their differences are of higher logarithmic order.

The finite limiting curves in Figure~\ref{fig:log-accuracy-k4} also
illustrate that the subleading terms generated by the different
prescriptions are not identical. In particular, the difference between the two Laplace-space inversions is already sizeable for moderately large values of $\lambda_\tau$, while the analytic Laplace-space and direct-space formulations remain somewhat closer over the range shown. Such differences are not an inconsistency: they reflect the freedom in organising terms that are unconstrained at the nominal resummation accuracy. Their numerical size provides useful information on the residual resummation ambiguity, which can
be compared with the perturbative uncertainty obtained from scale
variations in the phenomenological predictions below.

\begin{figure}[h]
    \centering
    \includegraphics[width=0.85\linewidth]{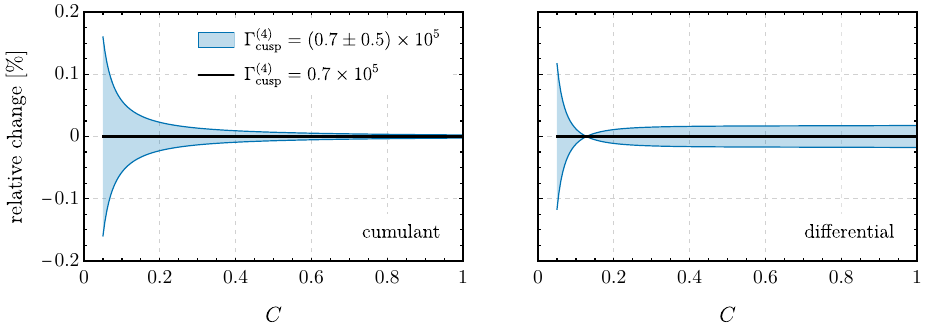}
    \caption{Relative change of the resummed cumulant (left) and differential distribution (right) when the five-loop cusp anomalous dimension is varied within $\Gamma_\mathrm{cusp}^{(4)} = (0.7 \pm 0.5) \times 10^5$, normalised to the central value $\Gamma_\mathrm{cusp}^{(4)} = 0.7 \times 10^5$. Shown is the N$^4$LL prediction obtained in the CTTW scheme without matching to fixed order for $Q = m_Z$ and $\alpha_s(m_Z) = 0.118$.}
  \label{fig:gamma4-impact}
\end{figure}

We finally investigate the dependence of the result on the five-loop cusp anomalous dimension. This is the only perturbative ingredient entering the N$^4$LL resummation that is not presently known exactly. We use as our central value~\cite{Herzog:2018kwj}
\begin{equation}
    \Gamma_{\rm cusp}^{(4)} = 0.7\times10^5
\end{equation}
and vary it within the estimate
\begin{equation}
    \Gamma_{\rm cusp}^{(4)}
    = (0.7\pm0.5)\times10^5\,.
\end{equation}
Figure~\ref{fig:gamma4-impact} shows the corresponding relative variation of the resummed cumulant and differential distribution at
$Q=m_Z$ and $\alpha_s(m_Z)=0.118$. The effect is very small over the bulk of the perturbative region and grows only towards very small values of $C$, where the hierarchy of scales becomes large and the soft scale approaches the non-perturbative regime. It stays below $0.02\%$ for $C > 0.2$ and below $0.2\%$ everywhere. In the region relevant for the matched phenomenological predictions, the uncertainty associated with $\Gamma_{\rm cusp}^{(4)}$ is therefore negligible compared with the other sources of perturbative uncertainty (cf.~Sec.~\ref{sec:matching}).
This observation justifies treating the prediction obtained with the
estimated five-loop cusp coefficient as an N$^4$LL result for practical purposes. Our predictions can be updated straightforwardly once the exact five-loop coefficient becomes available.

%% file: Sections/5-matching.tex
The resummed predictions discussed in the previous section provide a reliable description of the C-parameter distribution in the dijet region, $\tau_C\ll 1$, where the fixed-order expansion is spoiled by large logarithms of $\tau_C$. Away from this region, however, these logarithms are no longer parametrically enhanced and the full fixed-order calculation provides the appropriate description of the cross section. In order to obtain a prediction valid over the entire range of the observable, the two results must therefore be matched consistently.

In this work we match the N$^4$LL resummation to the fixed-order result through $\mathcal{O}(\alpha_s^3)$. We adopt an additive matching scheme, which for the cumulative distribution can be written as
\begin{equation}
    \Sigma_{\rm match}(\tau_C) = \Sigma_{\rm resum}(\tau_C) + \Sigma_{\rm FO}(\tau_C) - \left. \Sigma_{\rm resum}(\tau_C)\right|_{\rm FO} \, .
    \label{eq:additive_matching}
\end{equation}
Here $\Sigma_{\rm FO}$ denotes the fixed-order cumulative distribution through $\mathcal{O}(\alpha_s^3)$, while $\left.\Sigma_{\rm resum}\right|_{\rm FO}$ is the expansion of the resummed
result to the same perturbative order. The last term removes the
contributions that are common to the fixed-order and resummed calculations, thereby avoiding double counting. Equivalently, for the differential distribution one has
\begin{equation}
    \frac{1}{\sigma_0}\frac{\d\sigma_{\rm match}}{\d\tau_C} = \frac{1}{\sigma_0}\frac{\d\sigma_{\rm resum}}{\d\tau_C} + \frac{1}{\sigma_0}\frac{\d\sigma_{\rm FO}}{\d\tau_C} - \left. \frac{1}{\sigma_0}\frac{\d\sigma_{\rm resum}}{\d\tau_C} \right|_{\rm FO} \, .
    \label{eq:additive_matching_diff}
\end{equation}
By construction, Eqs.~\eqref{eq:additive_matching} and \eqref{eq:additive_matching_diff} reproduce the complete fixed-order result through $\mathcal{O}(\alpha_s^3)$ upon expansion in $\alpha_s$, while retaining the all-order resummation of the logarithmically enhanced terms in the dijet region.
We use the above matching schemes to combine the three resummed predictions (i.e. CTTW, MP and SCET schemes) obtained in the previous section with the fixed-order calculation. 
The fixed-order predictions through ${\cal O}(\alpha_s^3)$ were obtained with the \texttt{NNLOJET} program~\cite{Fox:2024bfp,NNLOJET:2025rno,Fox:2025vxj}, in the form of histograms in C with a bin width of 0.01. All results in this section are given for $Q = m_Z$, $\alpha_s(m_Z) = 0.118$ and $n_f = 5$. The matched differential distributions are presented in the bins of the fixed-order calculation.

\subsection{Prescriptions to switch off the resummation away from the dijet region}

\begin{figure}[h]
    \centering
    \includegraphics[width=0.7\linewidth]{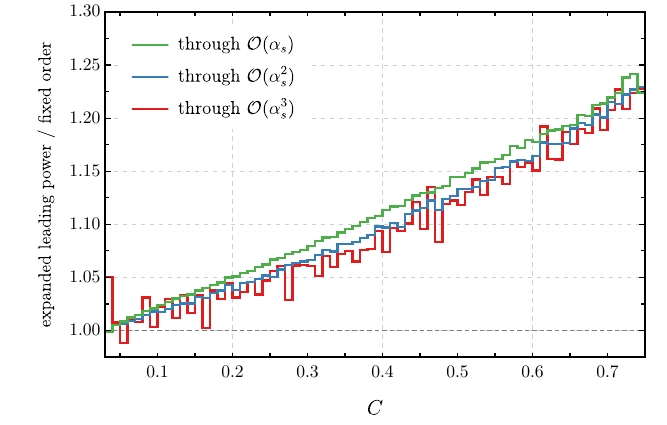}
    \caption{Ratio of the expanded leading-power spectrum to the fixed-order result at different perturbative orders.}\label{fig:non-sing}
\end{figure}

A key element of the matching is a prescription to turn off the logarithms away from the dijet region where the resummation is formally valid. We will review and compare different prescriptions, to assess the impact of the matching prescription on the final result for the C-parameter distribution. In order to decide at which scales the resummation should be turned off, in Fig.~\ref{fig:non-sing} we display the ratio of the expansion of the leading-power resummation formula (with canonical logarithms) to the fixed-order distribution at the three different perturbative orders considered here. We observe that the leading-power expansion approximates the fixed-order spectrum to within about $20\%$ for $C\leq0.7$, with substantially better agreement over most of this range.

%
%
We stress that this comparison does not depend either on the resummation scheme or on the prescription to turn off the logarithms, in that at N$^4$LL these aspects do not modify the strict leading-power spectrum through $\alpha_s^3$.
The observed dominance of the leading-power contribution motivates retaining
resummation into the bulk of the distribution and switching it off around
$C \sim 0.7$.

We will now describe different prescriptions to switch off the resummed logarithms away from the dijet limit in each of the resummation schemes considered in our study.

\paragraph{Analytic Laplace inversion (CTTW scheme):} We start by discussing the prescription to switch off the logarithms in the prediction obtained via the CTTW-like inversion of the Laplace transform. We begin from the cumulative distribution in Eq.~\eqref{eq:CTTW-cumulant} and, following Ref.~\cite{vanBeekveld:2025zjh}, restore its dependence on the renormalisation scale $\mu_R = x_R \: Q$ and on the resummation scale $\mu_L = x_L \: Q$ in the following two steps:
\begin{itemize}
    \item We express the strong coupling at a given scale $\alpha_s(\mu)$ in terms of $\alpha_s(\mu_R)$, and expand in $\alpha_s(\mu_R)$ at fixed
    \begin{equation}
        \lambda_\tau = \frac{\beta_0}{4\pi} \, \alpha_s(\mu_R) \ln\frac{1}{\tau_C}
    \end{equation}
    through ${\cal O}(\alpha^3_s(\mu_R))$.
    \item We shift the resummed logarithm according to
    \begin{equation}
        \lambda_\tau \to \tilde{\lambda}_\tau + \frac{\beta_0}{4\pi} \, \alpha_s(\mu_R) \ln\frac{Q}{\mu_L} \, , \qquad \tilde{\lambda}_\tau = \frac{\beta_0}{4\pi} \, \alpha_s(\mu_R) \ln\frac{\mu_L}{Q \: \tau_C}\,,
    \end{equation}
    and expand in $\alpha_s(\mu_R)$ at fixed $\tilde \lambda_\tau$ through ${\cal O}(\alpha^3_s(\mu_R))$.
\end{itemize}
After these two steps the exponent $\mathcal{F}_0$ of Eq.~\eqref{eq:CTTW-cumulant} depends on $\tilde{\lambda}_\tau$, and for $\mu_L \neq Q$ it no longer vanishes at $\tilde{\lambda}_\tau = 0$. We therefore reorganise the result as
\begin{equation}
    \Sigma_\mathrm{CTTW}(\tau_C) = \widetilde{K}\big(\alpha_s(\mu_R), \tilde{\lambda}_\tau\big) \, e^{\mathcal{F}_0(\tilde{\lambda}_\tau) - \mathcal{F}_0(0)} \, , \label{eq:CTTW-cumulant-2}
\end{equation}
where the prefactor $\widetilde{K}$ collects the constant $K(\alpha_s)$, the factor $e^{\mathcal{F}_0(0)}$, and all the terms originating from the derivatives of $1/\Gamma(1-\mathcal{F}_1)$, and is expanded at fixed $\tilde{\lambda}_\tau$ through $\mathcal{O}(\alpha_s^3(\mu_R))$. The terms dropped in this way are of $\mathcal{O}(\alpha_s^4)$ and hence beyond N$^4$LL accuracy. With this organisation the exponent vanishes at $\tilde{\lambda}_\tau = 0$, where $\Sigma_\mathrm{CTTW}$ reduces to a polynomial of degree three in $\alpha_s(\mu_R)$.

In this scheme we perform the matching at the level of the differential distribution, which follows from Eq.~\eqref{eq:CTTW-cumulant-2} by differentiating at fixed $\mu_L$
\begin{equation}
    \frac{1}{\sigma_0} \frac{\d\sigma_\mathrm{CTTW}}{\d \tau_C} = - \frac{\beta_0}{4\pi} \, \frac{\alpha_s(\mu_R)}{\tau_C} \, \frac{\partial \Sigma_\mathrm{CTTW}}{\partial \tilde{\lambda}_\tau} \, , \label{eq:CTTW-differential}
\end{equation}
and its fixed-order expansion is obtained by expanding Eq.~\eqref{eq:CTTW-differential} in $\alpha_s(\mu_R)$ at fixed $\ln\tau_C$. Through the order of the matching this expansion is independent of $\mu_L$, so that the dependence of the matched result on the resummation scale resides entirely in terms beyond the fixed-order accuracy.

The resummation is switched off by promoting the resummation scale to a function of the observable as in Ref.~\cite{vanBeekveld:2025zjh}, $\mu_L\to\bar\mu_L(\tau_C)=\bar x_L(\tau_C)\:Q$, which is inserted in Eq.~\eqref{eq:CTTW-differential} and in its expansion after the derivative has been taken. We use the profile
\begin{equation}
\label{eq:xL-profile}
\bar x_L(\tau_C)=
\begin{cases}
x_L \, , & \tau_C \le \tau_a \, , \\[4pt]
x_L^{\:p(z)} \, r_*^{1-p(z)} \, , & \tau_a < \tau_C < \tau_b \,  .
\end{cases}
\end{equation}
Here
\begin{equation}
    p(z) = (1-z)^5 \, (1+5z+15z^2) \, , \qquad z = \frac{\tau_C - \tau_a}{\tau_b - \tau_a} \, ,
\end{equation}
with $\tau_a = C_a/6$ and $\tau_b = C_b/6$, where we choose $C_a=0.65$ and $C_b=0.8$. The function $p(z)$ decreases monotonically from $p(0)=1$ to $p(1)=0$, with vanishing first and second derivatives at both ends. Below $\tau_a$ the resummation scale is thus kept at its canonical value, and the central choice $x_L=1$ corresponds to resumming logarithms of $1/\tau_C=6/C$. Between $\tau_a$ and $\tau_b$ the scale is smoothly lowered towards $r_*\:Q$, which is fixed by requiring that the matched result coincides with the fixed-order one at $\tau_b$, such that
\begin{equation}
    \frac{1}{\sigma_0} \frac{\d \sigma_\mathrm{CTTW}}{\d \tau_C} - \frac{1}{\sigma_0} \frac{\d \sigma_\mathrm{CTTW}}{\d \tau_C} \bigg|_\mathrm{FO} = 0 \quad \text{at $\tau_C = \tau_b$ and $\Bar{x}_L = r_*$} \, . \label{eq:CTTW-remainder}
\end{equation}
We compute $r_*$ for every logarithmic accuracy and every combination of scales in the variations that determine the uncertainty. At N$^4$LL, for central scales, we find $r_* = 0.053$. 
For $\tau_C \geq \tau_b$ we then drop the remainder in Eq.~\eqref{eq:CTTW-remainder} and use only the fixed-order result, ensuring that no resummation survives above this value of $\tau_C$. 
At small C the argument of the coupling in the Sudakov exponent approaches the Landau singularity. To prevent this we freeze the resummed logarithm by means of the replacement
\begin{equation}
\bar x_L(\tau_C) \to \min \Big\{ \bar x_L(\tau_C) \, , \, \tau_C \: \frac{\mu_R}{Q_0} \Big\} \, , \qquad Q_0 = 1~{\rm GeV} \, ,
\end{equation}
so that $\tilde{\lambda}_\tau \le 0.33$ for $\mu_R = Q$, well below the singularity at $\tilde{\lambda}_\tau = 1/2$. The perturbative uncertainties are estimated by varying $\mu_R$ and $\mu_L$ independently by a factor of two around their central values $\mu_R = \mu_L = Q$, i.e. $x_L, x_R \in \{\frac{1}{2}, 1, 2 \}$, and taking the envelope of the resulting nine predictions.

\paragraph{Numerical Laplace inversion (MP scheme):} For the prediction obtained numerically via the Minimal Prescription, we devise a new procedure to switch off the resummation that acts as a deformation of the inverse Laplace transform. We first reinstate the perturbative scales as above, but in Laplace space, i.e. at the level of the integrand in Eq.~\eqref{eq: cumulant N-integral}:
\begin{itemize}
    \item We express $\alpha_s(\mu)$ in terms of $\alpha_s(\mu_R)$ and expand in $\alpha_s(\mu_R)$ at fixed
    \begin{equation}
        \lambda = \frac{\beta_0}{4\pi} \, \alpha_s(\mu_R) \ln N
    \end{equation}
    through ${\cal O}(\alpha^3_s(\mu_R))$.
    \item We shift the resummed logarithm according to
    \begin{equation}
        \lambda \to \tilde{\lambda} + \frac{\beta_0}{4\pi} \, \alpha_s(\mu_R) \ln\frac{Q}{\mu_L} \, , \qquad \tilde{\lambda} = \frac{\beta_0}{4\pi} \, \alpha_s(\mu_R) \ln\frac{\mu_L N}{Q} \, ,
    \end{equation}
    and expand in $\alpha_s(\mu_R)$ at fixed $\tilde \lambda$ through ${\cal O}(\alpha^3_s(\mu_R))$.
\end{itemize}
We then modify the inverse Laplace transform by replacing the exponential dependence on $\tau_C$ in the integration kernel with 
\begin{equation}\label{eq:Nspace-modlog}
     e^{\tau_C N} \to e^{\omega(\tau_C) N} \, ,
\end{equation}
where
\begin{equation}
\omega(\tau_C) =
\begin{cases}
\tau_C \, , & \tau_C \le \tau_a \, , \\[2pt]
m(\tau_C) \, , & \tau_a < \tau_C < \tau_b \, , \\[2pt]
(\tau_a + \tau_b)/2 \, , & \tau_C \ge \tau_b \, .
\end{cases}
\end{equation}
Here $m(\tau_C) = m_0 + \sum_{k=2}^{2s} m_{k} \, \tau_C^{k}$ is a polynomial whose coefficients are fixed by requiring that $\omega$ and its first $s-1$ derivatives are continuous at $\tau_a$ and $\tau_b$. In practice we set $s=4$ in our predictions. We use the same values for $\tau_a$ and $\tau_b$ as in the CTTW scheme above. After the change of variables $x=N\omega(\tau_C)$, the deformation amounts to replacing the large logarithm $\ln(1/\tau_C)$ by $\ln(1/\omega(\tau_C))$. The resummation is therefore unchanged for $\tau_C\le\tau_a$, while for $\tau_C\ge\tau_b$ the resummed cumulant becomes independent of $\tau_C$. The matching is performed at the level of the cumulant, and the differential distribution in each bin is obtained by taking a numerical derivative. At variance with the CTTW prescription, where the dependence on the profiled resummation scale cancels order by order in $\alpha_s(\mu_R)$ in the expansion of the resummation formula, Eq.~\eqref{eq:Nspace-modlog} introduces a dependence on $\omega(\tau_C)$ at every order in $\alpha_s(\mu_R)$. This dependence cancels against the expansion of the resummation in the matching formula~\eqref{eq:additive_matching}, leaving behind a residual dependence of order N$^5$LL+${\cal O}(\alpha_s^4)$. As in the CTTW scheme, perturbative uncertainties are estimated from the envelope of the nine predictions obtained with $x_R,x_L\in\{\frac{1}{2},1,2\}$.

\paragraph{Direct-space resummation (SCET scheme):} 

For the SCET scheme discussed in Section~\ref{sec:direct_space}, we adopt the profile functions of Ref.~\cite{Hoang:2014wka}. Profile functions are C-dependent functions which are designed so that the hard, jet, and soft scales satisfy the following scaling relations in different regions of C, with smooth transitions between the three regions:
\begin{itemize}
    \item Non-perturbative region, $C\lesssim \frac{3 \pi \Lambda_{\mathrm{QCD}}}{Q}$: \\
    $$
    \mu_H \sim Q\,,
    \quad 
    \mu_J \sim \sqrt{\Lambda_{\mathrm{QCD}} Q}\,,
    \quad
    \mu_S \sim \Lambda_{\mathrm{QCD}}\,.
    $$
    \item Resummation region,
$\frac{3 \pi \Lambda_{\mathrm{QCD}}}{Q}\ll C < \frac{3}{4}$: \\
    $$
    \mu_H \sim Q\,,
    \quad 
    \mu_J\sim Q\sqrt{\frac{C}{6}}\,,
    \quad
    \mu_S \sim Q\frac{C}{6}\,.
    $$
    \item Fixed-order region, $C>\frac{3}{4}$: 
    $$
    \mu_H \sim \mu_J \sim \mu_S \sim Q\,.
    $$
\end{itemize}
In Ref.~\cite{Hoang:2014wka}, the hard scale is taken to be constant in C. Specifically, 
\begin{equation}
    \mu_H = e_H \, Q\,,
\end{equation}
where $e_H$ is varied from $0.5$ to $2$.
The profile function for the soft scale is taken to be a piecewise function, 
\begin{equation} \label{eq:muSprofile}
 \mu_{S}(C) = \left\{ 
 \begin{array}{@{}ll@{}}
 \mu_0 & \quad 0 \le C < t_0 \, , \\[4pt]
 \mu_0 - F_S\!\left(C;\,t_0,t_1,\,\mu_0,\,-\tfrac{r_s\mu_H}{6}\right)
      & \quad t_0 \le C < \tfrac{t_0+t_1}{2} \, , \\[4pt]
 \tfrac{r_s\mu_H}{6}\,C + F_S\!\left(C;\,t_1,t_0,\,\mu_0,\,-\tfrac{r_s\mu_H}{6}\right)
      & \quad \tfrac{t_0+t_1}{2} \le C < t_1 \, , \\[4pt]
 \tfrac{r_s\mu_H}{6}\,C & \quad t_1 \le C < t_2 \, , \\[4pt]
 \tfrac{r_s\mu_H}{6}\,C - F_S\!\left(C;\,t_2,t_s,\,-\mu_H,\,\tfrac{r_s\mu_H}{6}\right)
      & \quad t_2 \le C < \tfrac{t_2+t_s}{2} \, , \\[4pt]
 \mu_H + F_S\!\left(C;\,t_s,t_2,\,-\mu_H,\,\tfrac{r_s\mu_H}{6}\right)
      &  \quad \tfrac{t_2+t_s}{2} \le C < t_s \, , \\[4pt]
 \mu_H &  \quad t_s \le C < 1 \, .
 \end{array}
 \right.
\end{equation}
Three linear segments (corresponding to the three physical regions listed above) are joined using a quadratic function
\begin{equation}
  F_S(C;\,t_a,t_b,\alpha,\beta)
  = \frac{\bigl[\,4\alpha+\beta\,(t_a+3t_b)\,\bigr](C-t_a)^2}{2\,(t_b-t_a)^2}.
\end{equation}
The resulting $\mu_S(C)$ and its first derivative are continuous. The parameter $\mu_0$ determines the value of the soft scale at $C=0$ and the parameter $r_s$ determines the slope in the resummation region. The parameters $\{t_0, t_1, t_2, t_s\}$ control the boundaries between the regions of C. As the boundaries of the non-perturbative region are $Q$-dependent, Ref.~\cite{Hoang:2014wka} instead uses $n_i$ as the profile-function parameters, defined via
\begin{equation}
    t_i=n_i \frac{1 \GeV}{Q}\,, \qquad i \in \{0,1\}\,.
\end{equation}
We follow this scale setting procedure, although we emphasise that we do not include non-perturbative effects in our predictions. 

Finally, the jet scale is taken to be
\begin{align}
\mu_J(C)&=\begin{cases} 
      \left( 1+ e_J(C-t_s)^2\right)\sqrt{\mu_S \mu_H} & C \leq t_s \, , \\
      \mu_H & C > t_s \, ,
   \end{cases}
\end{align}
where $e_J$ is a further parameter.

Five of the profile-function parameters are varied independently to form the theory uncertainty bands for the SCET-scheme prediction. The ranges of values we sampled in this work are listed in Table \ref{tab:SCETparams}. This largely follows the values used in Ref.~\cite{Hoang:2014wka}, with two exceptions. Firstly, we set $r_s=1$. In Ref.~\cite{Hoang:2014wka}, a default value of $r_s=2$ was used. At N$^4$LL accuracy, the variation of $r_s$ has a minimal impact on the results. We set $r_s=1$ for simplicity, such that the default scales in the resummation region are the canonical scales. For simplicity, we also fix $t_s=0.83$, as we find the variation of $t_s$ has little impact on the final results. When performing the additive matching to fixed-order perturbation theory, for each $e_H\in \{0.5,1,2\}$, we match to the fixed-order prediction at a renormalisation scale $\mu_R=e_H Q $.
Because the default SCET profile-scale choice lies close to a stationary point of the scale dependence for $0.1\lesssim C \lesssim 0.7$, producing an artificially narrow, one-sided upper edge, we symmetrise the SCET scale-variation band around its default central prediction using the larger of the upward and downward deviations. By contrast, the CTTW and MP bands are already fairly symmetric across this range and are left unsymmetrised.

\begin{table}[h]
\centering
\setlength{\colsep}{26pt}
\renewcommand{\arraystretch}{1.2}
\begin{tabular}{@{}l@{\hspace{\colsep}}c@{\hspace{\colsep}}c@{\hspace{\colsep}}c@{}}
\toprule
Parameter & Minimum & Default & Maximum \\
\midrule
$e_H$ & 0.5 & 1 & 2 \\
\addlinespace[2pt]
$e_J$ & $-0.5$ & 0 & 0.5 \\
\addlinespace[2pt]
$r_s$ & -- & 1 & -- \\
\addlinespace[2pt]
$n_0$ & 10 & 12 & 16 \\
\addlinespace[2pt]
$n_1$ & 22 & 25 & 28 \\
\addlinespace[2pt]
$t_2$ & 0.64 & 0.67 & 0.7 \\
\addlinespace[2pt]
$t_s$ & -- & 0.83 & -- \\
\addlinespace[2pt]
$\mu_0$ & -- & $1.1\GeV$ & -- \\
\bottomrule
\end{tabular}
\caption{The default value, and range of values sampled for the profile-function parameters used in this work.}
\label{tab:SCETparams}
\end{table}

\subsection{Results for the C-parameter distribution}

\begin{figure}[h]
    \centering
    \includegraphics[width=0.8\linewidth]{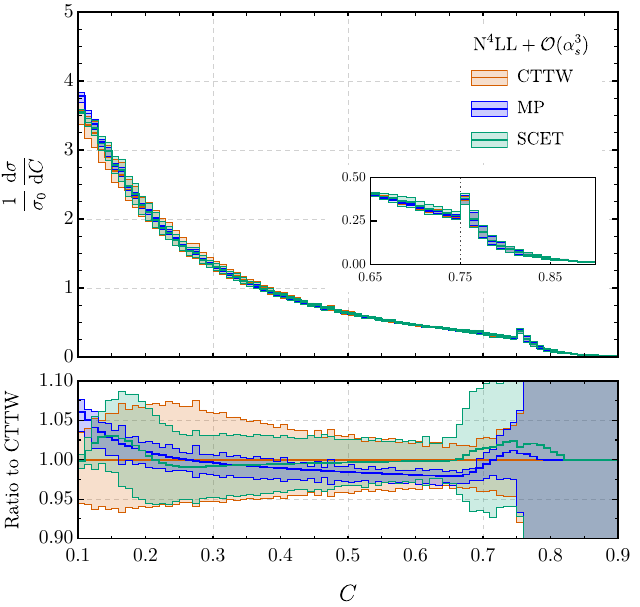}
    \caption{The N$^4$LL + $\mathcal{O}(\alpha_s^3)$ predictions in the CTTW, MP and SCET schemes. For the latter, we show the band obtained via scale variation as described in the text. For the CTTW and MP predictions, the common central values are $\mu_R = \mu_L = Q = m_Z$, and the bands are obtained by varying independently $\mu_R$ and $\mu_L$ by a factor of two around the central values.}\label{fig:matched}
\end{figure}

Figure~\ref{fig:matched} compares the matched C-parameter distributions obtained in the CTTW, MP and SCET schemes at N\(^{4}\)LL+\(\mathcal{O}(\alpha_s^3)\) accuracy. The lower panel displays the ratios to the central CTTW prediction, while the inset highlights the shoulder and the large-C tail. All predictions use the same fixed-order input through \(\mathcal{O}(\alpha_s^3)\), so their differences arise from the treatment of higher-order resummed contributions, the prescriptions used to switch off resummation, and the estimate of perturbative uncertainties.

We focus on comparing the predictions in the range $0.1\lesssim C \lesssim 0.7$, where extractions of the strong coupling constant are typically carried out. At larger values of C, near and above the shoulder at $C=3/4$, the convergence pattern is increasingly governed by the fixed-order calculation. Above the shoulder, the spectrum starts at \(\mathcal{O}(\alpha_s^2)\), so matching through \(\mathcal{O}(\alpha_s^3)\) supplies only its first correction. The larger relative uncertainties and stronger order dependence in the tail are therefore consistent with its lower perturbative accuracy. At smaller values of C, the distribution starts becoming very sensitive to hadronization effects, reflected in the fact that the scale of soft emissions $\sim Q \: C/6$ starts approaching the confinement regime and quickly becomes dominated by non-perturbative effects.

The three N\(^{4}\)LL predictions agree well over the resummation region. Their central values differ by a few percent over most of the range shown, with differences largely compatible with the corresponding uncertainty bands. The larger differences are observed between the MP scheme and the others, and they become especially pronounced for $C\lesssim 0.15$. The different resummation schemes start to differ in this region, as a consequence of the fact that they truncate the logarithmic series differently, and the series itself becomes badly convergent due to the vicinity of the Landau pole. 
The uncertainty bands of the different predictions also exhibit appreciable differences. These are due to different ways of probing higher-order effects in the various schemes. Overall, the size of the uncertainties is consistent across the different schemes, with the only notable exception being once again the MP scheme, which features a much narrower scale uncertainty band as previously noted in Ref.~\cite{Buonocore:2026kgu} in the study of the thrust distribution. 

These comparisons provide a non-trivial check of the stability of the prediction under changes of resummation scheme, and allow us to conclude that the C-parameter distribution can be predicted with a precision of ${\cal O}(3\!-\!5\%)$ over much of the range $0.1\lesssim C \lesssim 0.7$, where extractions of the strong coupling constant are typically performed.

\begin{figure}[h]
    \centering
    \includegraphics[width=\linewidth]{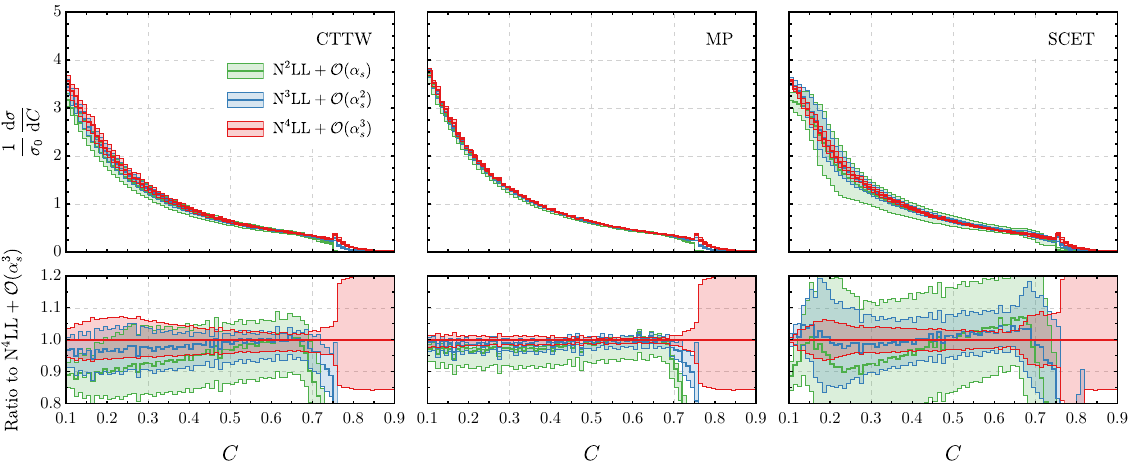}
    \caption{Perturbative convergence for the three matched predictions in the CTTW (left), MP (centre) and SCET (right) schemes.}\label{fig:convergence}
\end{figure}

Figure~\ref{fig:convergence} examines the perturbative convergence of the three schemes, by comparing the NNLL+\(\mathcal{O}(\alpha_s)\), N\(^{3}\)LL+\(\mathcal{O}(\alpha_s^2)\) and N\(^{4}\)LL+\(\mathcal{O}(\alpha_s^3)\) predictions. In the resummation region, all three show encouraging stability as the accuracy is increased, with substantial overlap between successive uncertainty bands. The MP sequence exhibits particularly small shifts between successive central predictions, which is reflected in the narrow perturbative uncertainty band noticed above.

%% file: Sections/6-conclusions.tex
In this work we have presented the first resummation of the C-parameter distribution in $e^+e^-$ annihilation at N$^4$LL accuracy and its matching to the fixed-order prediction through $\mathcal{O}(\alpha_s^3)$. A central ingredient of this calculation is the three-loop C-parameter soft function, which we have computed here for the first time. Together with the known hard and jet functions, the four-loop non-cusp anomalous dimensions and the five-loop QCD beta function, this provides all observable-dependent perturbative ingredients required for N$^4$LL resummation. The only remaining formally unknown quantity is the five-loop cusp anomalous dimension, for which a phenomenologically adequate numerical estimate is available and adopted here.

The three-loop soft function was obtained using a semi-numerical method based on separating the maximally non-Abelian contribution into an inclusive approximation and a finite observable-dependent correction. The inclusive contribution contains the complete singular structure and can be obtained from the known fully differential soft function, while the remaining correction is finite in four dimensions and can be evaluated numerically. This strategy provides an efficient route to high-order soft functions for non-trivial event-shape measurements and should be applicable more broadly to other two-jet observables.

We have implemented the N$^4$LL resummation using three different prescriptions. Two are formulated in Laplace space, with the inverse transform performed either numerically using the Minimal Prescription or analytically, while the third carries out the resummation directly in momentum space. We have verified numerically that their differences start beyond the claimed N$^4$LL accuracy and are under control within the corresponding perturbative uncertainties. The comparison therefore provides both a non-trivial validation of the calculation and a direct way of assessing the numerical relevance of formally subleading resummation effects.

We have also studied the impact of the unknown exact five-loop cusp anomalous dimension. Varying its value over the currently estimated range produces only a very small change in the resummed C-parameter distribution, except deep in the region where the soft scale becomes very small. We therefore conclude that the present uncertainty on this quantity has a negligible impact on the phenomenological precision of the N$^4$LL prediction.

Matching the resummed calculation to the $\mathcal{O}(\alpha_s^3)$ fixed-order distribution yields a prediction that retains the resummation of the logarithmically enhanced terms in the dijet region while recovering the fixed-order accuracy away from it. This constitutes the highest perturbative accuracy currently available for the C-parameter and provides a natural starting point for future precision phenomenology.

Several extensions are particularly interesting. On top of the detailed study of perturbative uncertainties performed in this article, phenomenological applications will require the incorporation of non-perturbative corrections, whose treatment is especially important in the peak and transition regions, as well as heavy-quark mass corrections and QED effects. Together with future high-statistics $e^+e^-$ data, these studies are necessary to make the C-parameter one of the benchmark observables for precision QCD studies at future lepton colliders.

%% file: Sections/99-appendix.tex
\section{Plus distributions}
\label{app:plus_distributions}

The plus distributions are defined as
\begin{align}
\mathcal{L}_{n}(x)=\left[\frac{\Theta(x) \ln^n x}{x}\right]_+
\,, \qquad
\mathcal{L}^{a}(x)=\left[\frac{\Theta(x)}{x^{1-a}}\right]_+
\,, \qquad
\mathcal{L}_{n}^{a}(x)=\left[\frac{\Theta(x) \ln^n x }{x^{1-a}}\right]_+\,,
\end{align}
and we adopt the convenient notation
\begin{equation}
    \mathcal{L}_{n}(k,\mu) = \frac{1}{\mu}\mathcal{L}_{n}\left(\frac{k}{\mu}\right)\,,
    \qquad \mathcal{L}^{a}(k,\mu) = \frac{1}{\mu}\mathcal{L}^{a}\left(\frac{k}{\mu}\right)\,,
    \qquad
    \mathcal{L}^{a}_{n}(k,\mu) = \frac{1}{\mu}\mathcal{L}_{n}^{a}\left(\frac{k}{\mu}\right)
    \,.
\end{equation}
They act on a smooth test function $f(x)$ on the interval $[0, 1]$ as
\begin{equation}
    \int_0^1 \d x \, \mathcal{L}_n(x) \: f(x) = \int_0^1 \d x \, \frac{\ln^n(x)}{x} \: \big[ f(x) - f(0) \big] \, .
\end{equation}
In order to obtain the Laplace-transformed soft and jet functions required for the resummation in Laplace space, we consider the integration up to infinity and write it as
\begin{equation}
    \int_0^\infty \d x \, \mathcal{L}_n(x) \: f(x) = \int_0^\infty \d x \, \frac{\ln^n(x)}{x} \: \big[ f(x) - f(0) \: \Theta(1-x) \big] \, .
\end{equation}
With the Laplace kernel $f(x) = e^{-N x}$, the transformed plus distributions are given by the integral
\begin{equation}
    \int_0^\infty \d x \, e^{-N x} \mathcal{L}_n(x) = \int_0^\infty \d x \, \frac{\ln^n(x)}{x} \: \big[ e^{-N x} - \Theta(1-x) \big] \, ,
\end{equation}
which can be evaluated by defining the generating function
\begin{equation}
    G(N, a) = \int_0^\infty \d x \, \frac{x^a}{x} \: \big[ e^{-N x} - \Theta(1-x) \big] = \frac{\Gamma(a)}{N^a} - \frac{1}{a} \, ,
\end{equation}
such that the $n$-th derivative of $G(N, a)$ at $a=0$ yields the Laplace transform of $\mathcal{L}_n(x)$. Explicitly, the transformation rules up to the logarithmic power required in this work read
\begin{align}
    \mathcal{L}_0(x) &\to L_N \, , \\[4pt]
    \mathcal{L}_1(x) &\to \frac{L_N^2}{2} + \frac{\zeta_2}{2} \, , \notag \\[4pt]
    \mathcal{L}_2(x) &\to \frac{L_N^3}{3} + \zeta_2 \, L_N - \frac{2}{3} \: \zeta_3 \, , \notag \\[4pt]
    \mathcal{L}_3(x) &\to \frac{L_N^4}{4} + \frac{3}{2} \: \zeta_2 \, L_N^2 - 2 \: \zeta_3 \, L_N + \frac{27}{8} \: \zeta_4 \, , \notag \\[4pt]
    \mathcal{L}_4(x) &\to \frac{L_N^5}{5} + 2 \: \zeta_2 \, L_N^3 - 4 \: \zeta_3 \, L_N^2 + \frac{27}{2} \: \zeta_4 \, L_N - 4 \: \zeta_2 \: \zeta_3 - \frac{24}{5} \: \zeta_5 \, , \notag \\[4pt]
    \mathcal{L}_5(x) &\to \frac{L_N^6}{6} + \frac{5}{2} \: \zeta_2 \, L_N^4 - \frac{20}{3} \: \zeta_3 \, L_N^3 + \frac{135}{4} \: \zeta_4 \, L_N^2 - \left( 20 \: \zeta_2 \: \zeta_3 + 24 \: \zeta_5 \right) L_N + \frac{20}{3} \: \zeta_3^2 + \frac{915}{16} \: \zeta_6 \, , \notag
\end{align}
where $L_N = \ln(N_0/N)$ and $N_0 = e^{-\gamma_E}$.

\section{Perturbative ingredients}
\label{app:constants}

In this appendix, we collect the perturbative expansions of the ingredients that enter the resummation. The quantities listed are:
\begin{itemize}
    \item the QCD beta function $\beta(\alpha_s)$ and the running coupling $\alpha_s(\mu)$
    \item the cusp and non-cusp anomalous dimensions $\Gamma_\mathrm{cusp}$, $\gamma_H$, $\gamma_J$ and $\gamma_S$
    \item the boundary constants of the hard, jet and soft functions
    \item the evolution kernels $\mathcal{A}_\gamma(\nu, \mu)$ and $\mathcal{S}(\nu, \mu)$
    \item the resummation functions $f_i(\lambda)$ and the constants $K^{(n)}$ are provided in the ancillary file \texttt{Cparameter-N4LL.m}
\end{itemize}

\subsection{Beta function}

We define the QCD beta function as
\begin{equation}
    \frac{\d \alpha_s(\mu)}{\d \ln \mu} = \beta(\alpha_s) = -2 \alpha_s \sum_{n=0}^\infty \Big( \frac{\alpha_s}{4\pi} \Big)^{n+1} \beta_n \, .
    \label{eq: beta function}
\end{equation}
The coefficients up to five loops read
\begin{align}
  \beta_0 \, &= \, \frac{11}{3} \, C_A - \frac{4}{3} \, T_F \, n_f \, , \\[8pt]
  \beta_1 \, &= \, \frac{34}{3} \, C_A^2 - \frac{20}{3} \, C_A \, T_F \, n_f - 4 \, C_F \, T_F \, n_f \, , \\[8pt]
  \beta_2 \, &= \, \frac{2857}{54} \, C_A^3 - \frac{1415}{27} \, C_A^2 \, T_F \, n_f - \frac{205}{9} \, C_F \, C_A \, T_F \, n_f \notag \\[3pt]
  &\quad + 2 \, C_F^2 \, T_F \, n_f + \frac{44}{9} \, C_F \, T_F^2 \, n_f^2 + \frac{158}{27} \, C_A \, T_F^2 \, n_f^2 \, , \\[8pt]
  \beta_3 \, &= \, \frac{149753}{6} + 3564 \, \zeta_3 + n_f \left( - \frac{1078361}{162} - \frac{6508}{27} \, \zeta_3 \right) \notag \\[3pt]
  &\quad + n_f^2 \left( \frac{50065}{162} + \frac{6472}{81} \, \zeta_3 \right) + \frac{1093}{729} \, n_f^3 \, , \\[8pt]
  \beta_4 \, &= \, \frac{8157455}{16} + \frac{621885}{2} \, \zeta_3 - \frac{88209}{2} \, \zeta_4 - 288090 \, \zeta_5 \notag \\[3pt]
  &\quad + n_f \left( - \frac{336460813}{1944} - \frac{4811164}{81} \, \zeta_3 + \frac{33935}{6} \, \zeta_4 + \frac{1358995}{27} \, \zeta_5 \right) \notag \\[3pt]
  & \quad+ n_f^2 \left( \frac{25960913}{1944} + \frac{698531}{81} \, \zeta_3 - \frac{10526}{9} \, \zeta_4 - \frac{381760}{81} \, \zeta_5 \right) \notag \\[3pt]
  & \quad+ n_f^3 \left( - \frac{630559}{5832} - \frac{48722}{243} \, \zeta_3 + \frac{1618}{27} \, \zeta_4 + \frac{460}{9} \, \zeta_5 \right) + n_f^4 \left( \frac{1205}{2916} - \frac{152}{81} \, \zeta_3 \right) ,
\end{align}
where we have substituted the QCD colour factors into the expressions for $\beta_3$ and $\beta_4$ to make them more compact. The reciprocal of the beta function has the perturbative expansion
\begin{equation}
    \frac{1}{\beta(\alpha_s)}=-\frac{1}{2\alpha_s\beta_0}\sum_{n=0}^\infty \left( \frac{\alpha_s}{4 \pi}\right)^{n-1}B_n\,,
\end{equation}
with coefficients
\begin{align}
  B_0 &= 1 \, , \\[4pt]
  B_1 &= - \frac{\beta_1}{\beta_0} \, , \\[4pt]
  B_2 &= \frac{\beta_1^2}{\beta_0^2} - \frac{\beta_2}{\beta_0} \, , \\[4pt]
  B_3 &= - \frac{\beta_1^3}{\beta_0^3} + \frac{2 \beta_1 \beta_2}{\beta_0^2} - \frac{\beta_3}{\beta_0} \, , \\[4pt]
  B_4 &= \frac{\beta_1^4}{\beta_0^4} - \frac{3 \beta_1^2 \beta_2}{\beta_0^3} + \frac{\beta_2^2}{\beta_0^2} + \frac{2 \beta_1 \beta_3}{\beta_0^2} - \frac{\beta_4}{\beta_0} \,.
\end{align}
Eq. \eqref{eq: beta function} can be solved in perturbation theory to obtain the resummed solution for the running coupling as
\begin{equation}
  \alpha_s(\mu) = \frac{\alpha_s(\mu_R)}{X} \left\{ 1 + \sum_{n = 1}^{4} \left( \frac{\alpha_s(\mu_R)}{4 \pi} \right)^n \frac{P_n(X)}{X^n} \right\} \, .
\end{equation}
Here we have defined the one-loop running factor
\begin{equation}
    X = 1 + \frac{\alpha_s(\mu_R)}{2\pi} \: \beta_0 \ln \frac{\mu}{\mu_R}\,.
\end{equation}
The expansion coefficients read:
\begin{align}
  P_1(X) &= B_1 \ln X \, , \\[8pt]
  P_2(X) &= B_2 \: (X - 1) + B_1^2 \ln X \: \big( \ln X - 1 \big) \, , \\[8pt]
  P_3(X) &= \frac{B_3}{2} \: (X^2 - 1) + B_1 \: B_2 \: \big( 1 - X + (2 \: X - 3) \ln X \big) \notag \\[2pt]
  &\quad + \frac{B_1^3}{2} \ln X \: \big( 2 - 5 \ln X + 2 \ln^2 X \big) \, , \\[8pt]
  P_4(X) &= \frac{B_4}{3} \: (X^3 - 1) + \frac{B_1 \: B_3}{2} \: \big( 1 - X^2 + 2 \: (X^2 - 2) \ln X \big) + B_2^2 \: (X - 1) \: (X - 2) \notag \\[2pt]
  &\quad + B_1^2 \: B_2 \: \big( X - 1 + (7 - 5 \: X) \ln X + 3 \: (X - 2) \ln^2 X \big) \notag \\[2pt]
  &\quad + \frac{B_1^4}{6} \ln X \: \big( {-} 6 + 27 \ln X - 26 \ln^2 X + 6 \ln^3 X \big) \, .
\end{align}

\subsection{Anomalous dimensions}

We expand the anomalous dimensions as
\begin{equation}
    \gamma(\alpha_s) = \sum_{n = 0}^{\infty} \left( \frac{\alpha_s}{4 \pi} \right)^{n + 1} \gamma^{(n)} \, ,
\end{equation}
with $\gamma \in \{\Gamma_\mathrm{cusp}, \gamma_H, \gamma_J, \gamma_S\}$. The cusp anomalous dimension coefficients are
\begin{align}
  \Gamma_\mathrm{cusp}^{(0)} &= 4 \: C_F \, , \\[8pt]
  \Gamma_\mathrm{cusp}^{(1)} &= \left(\frac{268}{9} - 8 \: \zeta_2\right) C_A \: C_F - \frac{80}{9} \: C_F \: T_F \: n_f \, , \\[8pt]
  \Gamma_\mathrm{cusp}^{(2)} &= \left(\frac{490}{3} - \frac{1072}{9} \: \zeta_2 + \frac{88}{3} \: \zeta_3 + 88 \: \zeta_4\right) C_A^2 \: C_F \notag \\[3pt]
  &\, + \left(-\frac{1672}{27} + \frac{320}{9} \: \zeta_2 - \frac{224}{3} \: \zeta_3\right) C_A \: C_F \: T_F \: n_f \notag \\[3pt]
  &\, + \left(-\frac{220}{3} + 64 \: \zeta_3\right) C_F^2 \: T_F \: n_f - \frac{64}{27} \: C_F \: T_F^2 \: n_f^2 \, , \\[8pt]
  \Gamma_\mathrm{cusp}^{(3)} &= \frac{337112}{9} - \frac{356480}{9} \: \zeta_2 + 28032 \: \zeta_3 + 64944 \: \zeta_4 - 4224 \: \zeta_2 \: \zeta_3 - \frac{34496}{3} \: \zeta_5 \notag \\[3pt]
  &\, - 32528 \: \zeta_6 - 1536 \: \zeta_3^2 \notag \\[3pt]
  &\, + n_f \left(-\frac{1377380}{243} + \frac{103360}{27} \: \zeta_2 - \frac{616640}{81} \: \zeta_3 - \frac{4928}{3} \: \zeta_4 + \frac{3328}{3} \: \zeta_2 \: \zeta_3 + \frac{25472}{9} \: \zeta_5\right) \notag \\[3pt]
  &\, + n_f^2 \left(\frac{71500}{729} - \frac{2432}{81} \: \zeta_2 + \frac{16640}{81} \: \zeta_3 - \frac{832}{9} \: \zeta_4\right) + n_f^3 \left(-\frac{128}{243} + \frac{256}{81} \: \zeta_3\right) ,
\end{align}
and for the five-loop contribution we use the approximation $\Gamma_\mathrm{cusp}^{(4)} = (0.7 \pm 0.5) \times 10^5$ for $n_f = 5$ from Ref.~\cite{Herzog:2018kwj}. The hard anomalous dimension coefficients are
\begin{align}
  \gamma_{H}^{(0)} &= -12 \: C_F \, , \\[8pt]
  \gamma_{H}^{(1)} &= \left(-\frac{1922}{27} - 44 \: \zeta_2 + 104 \: \zeta_3\right) C_A \: C_F + \left(-6 + 48 \: \zeta_2 - 96 \: \zeta_3\right) C_F^2 \notag \\[3pt]
  &\, + \left(\frac{520}{27} + 16 \: \zeta_2\right) C_F \: T_F \: n_f \, , \\[8pt]
  \gamma_{H}^{(2)} &= \left(-\frac{139345}{729} - \frac{28652}{81} \: \zeta_2 + \frac{14104}{9} \: \zeta_3 - 332 \: \zeta_4 - \frac{352}{3} \: \zeta_2 \: \zeta_3 - 544 \: \zeta_5\right) C_A^2 \: C_F \notag \\[3pt]
  &\, + \left(-151 + \frac{1640}{3} \: \zeta_2 - \frac{3376}{3} \: \zeta_3 + \frac{1976}{3} \: \zeta_4 - 64 \: \zeta_2 \: \zeta_3 - 480 \: \zeta_5\right) C_A \: C_F^2 \notag \\[3pt]
  &\, + \left(-58 - 72 \: \zeta_2 - 272 \: \zeta_3 - 576 \: \zeta_4 + 128 \: \zeta_2 \: \zeta_3 + 960 \: \zeta_5\right) C_F^3 \notag \\[3pt]
  &\, + \left(-\frac{69272}{729} + \frac{20752}{81} \: \zeta_2 - \frac{7712}{27} \: \zeta_3 + 176 \: \zeta_4\right) C_A \: C_F \: T_F \: n_f \notag \\[3pt]
  &\, + \left(\frac{11812}{27} - \frac{208}{3} \: \zeta_2 + \frac{2048}{9} \: \zeta_3 - \frac{1120}{3} \: \zeta_4\right) C_F^2 \: T_F \: n_f \notag \\[3pt]
  &\, + \left(\frac{38672}{729} - \frac{320}{9} \: \zeta_2 - \frac{128}{27} \: \zeta_3\right) C_F \: T_F^2 \: n_f^2 \, , \\[8pt]
  \gamma_{H}^{(3)} &= -\frac{44532742}{729} - \frac{1451368}{81} \: \zeta_2 + \frac{7648192}{27} \: \zeta_3 - \frac{4380872}{27} \: \zeta_4 - \frac{326336}{3} \: \zeta_2 \: \zeta_3 - \frac{4000864}{9} \: \zeta_5 \notag \\[6pt]
  &\, + \frac{4117588}{27} \: \zeta_6 + \frac{351424}{9} \: \zeta_3^2 + \frac{3970784}{81} \: \zeta_3 \: \zeta_4 + \frac{975488}{27} \: \zeta_2 \: \zeta_5 + \frac{5776664}{27} \: \zeta_7 \notag \\[3pt]
  &\, + n_f \left(\frac{1660571}{243} + \frac{3023144}{243} \: \zeta_2 - \frac{2439392}{243} \: \zeta_3 + \frac{300160}{81} \: \zeta_4 + \frac{462016}{81} \: \zeta_2 \: \zeta_3 \right. \notag \\[3pt]
  &\hspace{1.52cm} \left. + \frac{45376}{9} \: \zeta_5 - \frac{1951336}{243} \: \zeta_6 - \frac{221696}{27} \: \zeta_3^2\right) \notag \\[3pt]
  &\, + n_f^2 \left(-\frac{62251}{2187} - \frac{521944}{729} \: \zeta_2 - \frac{221504}{729} \: \zeta_3 + \frac{79264}{243} \: \zeta_4 - \frac{11264}{81} \: \zeta_2 \: \zeta_3 + \frac{51968}{81} \: \zeta_5\right) \notag \\[3pt]
  &\, + n_f^3 \left(\frac{299056}{19683} - \frac{128}{81} \: \zeta_2 - \frac{11392}{729} \: \zeta_3 - \frac{512}{81} \: \zeta_4\right) \, .
\end{align}
For the jet anomalous dimension we have
\begin{align}
  \gamma_{J}^{(0)} &= 6 \: C_F \, , \\[8pt]
  \gamma_{J}^{(1)} &= \left(\frac{1769}{27} + \frac{44}{3} \: \zeta_2 - 80 \: \zeta_3\right) C_A \: C_F + \left(3 - 24 \: \zeta_2 + 48 \: \zeta_3\right) C_F^2 \notag \\[3pt]
  &\, + \left(-\frac{484}{27} - \frac{16}{3} \: \zeta_2\right) C_F \: T_F \: n_f \, , \\[8pt]
  \gamma_{J}^{(2)} &= \left(\frac{412907}{1458} + \frac{1676}{81} \: \zeta_2 - \frac{11000}{9} \: \zeta_3 + 342 \: \zeta_4 + \frac{352}{3} \: \zeta_2 \: \zeta_3 + 464 \: \zeta_5\right) C_A^2 \: C_F \notag \\[3pt]
  &\, + \left(\frac{151}{2} - \frac{820}{3} \: \zeta_2 + \frac{1688}{3} \: \zeta_3 - \frac{988}{3} \: \zeta_4 + 32 \: \zeta_2 \: \zeta_3 + 240 \: \zeta_5\right) C_A \: C_F^2 \notag \\[3pt]
  &\, + \left(29 + 36 \: \zeta_2 + 136 \: \zeta_3 + 288 \: \zeta_4 - 64 \: \zeta_2 \: \zeta_3 - 480 \: \zeta_5\right) C_F^3 \notag \\[3pt]
  &\, + \left(\frac{10952}{729} - \frac{4720}{81} \: \zeta_2 + \frac{5312}{27} \: \zeta_3 - 184 \: \zeta_4\right) C_A \: C_F \: T_F \: n_f \notag \\[3pt]
  &\, + \left(-\frac{9328}{27} + \frac{128}{3} \: \zeta_2 - \frac{416}{9} \: \zeta_3 + \frac{656}{3} \: \zeta_4\right) C_F^2 \: T_F \: n_f \notag \\[3pt]
  &\, + \left(-\frac{27656}{729} + \frac{320}{27} \: \zeta_2 + \frac{512}{27} \: \zeta_3\right) C_F \: T_F^2 \: n_f^2 \, , \\[8pt]
  \gamma_{J}^{(3)} &= \frac{59722687}{729} - \frac{4029032}{81} \: \zeta_2 - \frac{2392432}{9} \: \zeta_3 + \frac{6359704}{27} \: \zeta_4 + \frac{305920}{3} \: \zeta_2 \: \zeta_3 + \frac{3286240}{9} \: \zeta_5 \notag \\[6pt]
  &\, - \frac{4370840}{27} \: \zeta_6 - \frac{345728}{9} \: \zeta_3^2 - \frac{4104352}{81} \: \zeta_3 \: \zeta_4 - \frac{881728}{27} \: \zeta_2 \: \zeta_5 - \frac{4597864}{27} \: \zeta_7 \notag \\[3pt]
  &\, + n_f \left(-\frac{2393885}{243} + \frac{80008}{243} \: \zeta_2 + \frac{2231264}{243} \: \zeta_3 - \frac{1377056}{81} \: \zeta_4 \right. \notag \\ 
  &\hspace{1.52cm} \left. - \frac{311360}{81} \: \zeta_2 \: \zeta_3 - \frac{88000}{27} \: \zeta_5 + \frac{2696864}{243} \: \zeta_6 + \frac{219520}{27} \: \zeta_3^2\right) \notag \\[3pt]
  &\, + n_f^2 \left(\frac{178927}{2187} + \frac{174280}{729} \: \zeta_2 + \frac{423488}{729} \: \zeta_3 + \frac{5344}{243} \: \zeta_4 - \frac{896}{81} \: \zeta_2 \: \zeta_3 - \frac{19136}{27} \: \zeta_5\right) \notag \\[3pt]
  &\, + n_f^3 \left(-\frac{214168}{19683} + \frac{128}{243} \: \zeta_2 + \frac{4096}{729} \: \zeta_3 + \frac{256}{27} \: \zeta_4\right) .
\end{align}
The soft anomalous dimension is obtained from the consistency relation $\gamma_S = -\gamma_H - 2\gamma_J$.

\subsection{Hard, jet and soft boundary constants}

In analogy to Eq.~\eqref{eq:Stilde_expand}, we expand the renormalised hard and jet functions as
\begin{align}
    H_\mathrm{ren} &= \sum_{n=0}^\infty \bigg( \frac{\alpha_s(\mu)}{4\pi} \bigg)^n H_\mathrm{ren}^{(n)} \, , & H_\mathrm{ren}^{(n)} &= H^{(n)}_0 + \sum_{k=1}^{2n} H^{(n)}_k \ln^k \bigg( \frac{Q}{\mu} \bigg) \, , \\[4pt]
    \widetilde{J}_\mathrm{ren} &= \sum_{n=0}^\infty \bigg( \frac{\alpha_s(\mu)}{4\pi} \bigg)^n \widetilde{J}_\mathrm{ren}^{(n)} \, , & \widetilde{J}_\mathrm{ren}^{(n)} &= \widetilde{J}^{(n)}_0 + \sum_{k=1}^{2n} \widetilde{J}^{(n)}_k \ln^k \bigg( \sqrt{\frac{N_0}{N}} \frac{Q}{\mu} \bigg) \, ,
\end{align}
with $H^{(0)}_0 = \widetilde{J}^{(0)}_0 = 1$. The logarithmic coefficients $H^{(n)}_k$ and $\widetilde{J}^{(n)}_k$ with $k \geq 1$ are fixed by the RGEs in Eqs.~\eqref{eq:RGE}--\eqref{eq:RGE-hard}, such that only the constants $H^{(n)}_0$, $\widetilde{J}^{(n)}_0$ and $\widetilde{S}^{(n)}_0$ are required as independent input. The hard constants are obtained from the three-loop quark form factor~\cite{Baikov:2009bg,Gehrmann:2010ue}. They read
\begin{align}
    H^{(1)}_0 &= \left(-16 + 14 \: \zeta_2\right) C_F \, , \\[8pt]
    H^{(2)}_0 &= \left(-\frac{51157}{324} + \frac{1061}{9} \: \zeta_2 + \frac{626}{9} \: \zeta_3 - 16 \: \zeta_4\right) C_A \: C_F \notag \\[3pt]
    &\, + \left(\frac{511}{4} - 166 \: \zeta_2 - 60 \: \zeta_3 + 201 \: \zeta_4\right) C_F^2 + \left(\frac{4085}{81} - \frac{364}{9} \: \zeta_2 + \frac{8}{9} \: \zeta_3\right) C_F \: T_F \: n_f \, , \\[8pt]
    H^{(3)}_0 &= \left(-\frac{51082685}{26244} + \frac{1193026}{729} \: \zeta_2 + \frac{505087}{243} \: \zeta_3 - \frac{4303}{54} \: \zeta_4 - \frac{2336}{3} \: \zeta_2 \: \zeta_3 \right. \notag \\[3pt]
    &\hspace{0.7cm} \left. - \frac{868}{9} \: \zeta_5 + \frac{4784}{27} \: \zeta_6 - \frac{2272}{9} \: \zeta_3^2\right) C_A^2 \: C_F \notag \\[3pt]
    &\, + \left(\frac{824281}{324} - \frac{406507}{162} \: \zeta_2 - \frac{52564}{27} \: \zeta_3 + \frac{92237}{27} \: \zeta_4 + \frac{3380}{3} \: \zeta_2 \: \zeta_3 \right. \notag \\[3pt]
    &\hspace{0.8cm} \left. - \frac{5512}{9} \: \zeta_5 - \frac{7390}{9} \: \zeta_6 + \frac{592}{3} \: \zeta_3^2\right) C_A \: C_F^2 \notag \\[3pt]
    &\, + \left(-\frac{5599}{6} + \frac{4339}{6} \: \zeta_2 - 460 \: \zeta_3 - 2076 \: \zeta_4 - 280 \: \zeta_2 \: \zeta_3 + 1328 \: \zeta_5 + \frac{27403}{18} \: \zeta_6 + 32 \: \zeta_3^2\right) C_F^3 \notag \\[3pt]
    &\, + \left(\frac{6800684}{6561} - \frac{806996}{729} \: \zeta_2 - \frac{17152}{27} \: \zeta_3 - \frac{700}{27} \: \zeta_4 + \frac{592}{3} \: \zeta_2 \: \zeta_3 - \frac{16}{3} \: \zeta_5\right) C_A \: C_F \: T_F \: n_f \notag \\[3pt]
    &\, + \left(-\frac{56963}{243} + \frac{54820}{81} \: \zeta_2 + \frac{52160}{81} \: \zeta_3 - \frac{29260}{27} \: \zeta_4 - \frac{592}{3} \: \zeta_2 \: \zeta_3 - \frac{1664}{9} \: \zeta_5\right) C_F^2 \: T_F \: n_f \notag \\[3pt]
    &\, + \left(-\frac{763724}{6561} + \frac{12896}{81} \: \zeta_2 - \frac{3328}{243} \: \zeta_3 + \frac{688}{27} \: \zeta_4\right) C_F \: T_F^2 \: n_f^2 \notag \\[3pt]
    &\, + \left(4 + 10 \: \zeta_2 + \frac{14}{3} \: \zeta_3 - \zeta_4 - \frac{80}{3} \: \zeta_5\right) \frac{d^{abc} d^{abc}}{N_c} \: N_{F,\gamma} \, .
\end{align}
The last term in $H^{(3)}_0$ is the singlet contribution, in which the virtual photon couples to a closed quark loop. Its colour factor is $d^{abc} d^{abc} / N_c = (N_c^2 - 1)(N_c^2 - 4) / N_c^2 = 40/9$ for $N_c = 3$, and its charge factor is $N_{F,\gamma} = \big( \sum_q e_q \big)^2 / \sum_q e_q^2$, where the sums run over the $n_f$ light flavours, giving $N_{F,\gamma} = 1/11$ for $n_f = 5$. The singlet term then amounts to $-1.08$, compared with $8998$ for the remaining terms of $H^{(3)}_0$. Since the hard function enters the cross section as an overall factor, including it would change our predictions by a negligible amount, and we therefore neglect it in our numerical results.

The constants of the jet function in Laplace space follow from the three-loop result of Ref.~\cite{Bruser:2018rad},
\begin{align}
    \widetilde{J}^{(1)}_0 &= \left(7 - 4 \: \zeta_2\right) C_F \, , \\[8pt]
    \widetilde{J}^{(2)}_0 &= \left(\frac{53129}{648} - \frac{155}{6} \: \zeta_2 - 18 \: \zeta_3 - \frac{37}{2} \: \zeta_4\right) C_A \: C_F \notag \\[3pt]
    &\, + \left(\frac{205}{8} - \frac{97}{2} \: \zeta_2 - 6 \: \zeta_3 + 61 \: \zeta_4\right) C_F^2 + \left(-\frac{4057}{162} + \frac{26}{3} \: \zeta_2\right) C_F \: T_F \: n_f \, , \\[8pt]
    \widetilde{J}^{(3)}_0 &= \left(\frac{50602039}{52488} - \frac{473129}{1458} \: \zeta_2 - \frac{160057}{243} \: \zeta_3 - \frac{1501}{9} \: \zeta_4 + \frac{1000}{9} \: \zeta_2 \: \zeta_3 \right. \notag \\[3pt]
    &\hspace{0.8cm} \left. - \frac{380}{9} \: \zeta_5 + \frac{3184}{27} \: \zeta_6 + \frac{1528}{9} \: \zeta_3^2\right) C_A^2 \: C_F \notag \\[3pt]
    &\, + \left(\frac{206197}{324} - \frac{79213}{81} \: \zeta_2 - \frac{17704}{27} \: \zeta_3 + \frac{20120}{27} \: \zeta_4 + \frac{2252}{9} \: \zeta_2 \: \zeta_3 \right. \notag \\[3pt]
    &\hspace{0.8cm} \left. + \frac{1616}{9} \: \zeta_5 + \frac{5887}{18} \: \zeta_6 - \frac{56}{3} \: \zeta_3^2\right) C_A \: C_F^2 \notag \\[3pt]
    &\, + \left(\frac{1173}{8} - \frac{1229}{6} \: \zeta_2 + 373 \: \zeta_3 + 832 \: \zeta_4 - 112 \: \zeta_2 \: \zeta_3 + 56 \: \zeta_5 - \frac{7423}{9} \: \zeta_6 - \frac{272}{3} \: \zeta_3^2\right) C_F^3 \notag \\[3pt]
    &\, + \left(-\frac{2942843}{6561} + \frac{137738}{729} \: \zeta_2 + \frac{8620}{81} \: \zeta_3 + \frac{16}{3} \: \zeta_4 - \frac{176}{9} \: \zeta_2 \: \zeta_3 + \frac{32}{3} \: \zeta_5\right) C_A \: C_F \: T_F \: n_f \notag \\[3pt]
    &\, + \left(-\frac{261587}{486} + \frac{27902}{81} \: \zeta_2 + \frac{11932}{81} \: \zeta_3 - \frac{6592}{27} \: \zeta_4 - \frac{64}{9} \: \zeta_2 \: \zeta_3 + \frac{32}{3} \: \zeta_5\right) C_F^2 \: T_F \: n_f \notag \\[3pt]
    &\, + \left(\frac{249806}{6561} - \frac{616}{27} \: \zeta_2 + \frac{4288}{243} \: \zeta_3 + \frac{56}{9} \: \zeta_4\right) C_F \: T_F^2 \: n_f^2 \, .
\end{align}
Finally, the constants of the soft function are related to the web constants given in Section~\ref{sec:soft} through the exponentiation relations in Eqs.~\eqref{eq:web-exponentiation-1}--\eqref{eq:web-exponentiation-3}.

\subsection{Evolution kernels}

In terms of the ratio of coupling constants at different scales
\begin{equation}
    r = \frac{\alpha_s(\mu)}{\alpha_s(\nu)} \, ,
\end{equation}
the single-integral kernels in Eq.~\eqref{eq:A-kernels} take the compact form
\begin{equation}
    \mathcal{A}_{\gamma}(\nu, \mu) = - \frac{1}{2 \beta_0} \bigg[ \gamma^{(0)} \ln r + \sum_{n \geq 1} \bigg( \frac{\alpha_s(\nu)}{4 \pi} \bigg)^n \, \frac{r^n - 1}{n} \sum_{i = 0}^{n} \gamma^{(i)} \: B_{n - i} \bigg] \, ,
\end{equation}
which holds for $\gamma \in \{\Gamma_\mathrm{cusp}, \gamma_H, \gamma_J, \gamma_S\}$. At N$^4$LL accuracy the sum over $n$ is truncated at $n = 4$ for the cusp and at $n = 3$ for the non-cusp anomalous dimensions. For the double-integral kernel in Eq.~\eqref{eq:S-kernel} we abbreviate $\Gamma_n \equiv \Gamma_\mathrm{cusp}^{(n)}$ and introduce
\begin{equation}
    R_n = \sum_{i = 0}^{n} \frac{\Gamma_i}{\Gamma_0} \: B_{n - i} \, ,
\end{equation}
in terms of which we write
\begin{align}
 \mathcal{S}(\nu,\mu) = \frac{\Gamma_0}{4 \beta_0^2} \sum_{n=-1}^3 \bigg(\frac{\alpha_s(\nu)}{4\pi}\bigg)^{n} \mathcal{S}_n \, .
\end{align}
The expansion coefficients are
\begin{align}
    \mathcal{S}_{-1} = 1 - \frac{1}{r} - \ln r \, , \qquad \mathcal{S}_0 = R_1 \: (1 - r + \ln r) - \frac{B_1}{2} \ln^2 r \, ,
\end{align}
and for $k \geq 1$ the general structure is
\begin{align}
    \mathcal{S}_k &= R_{k+1} \left( \frac{r^{k}-1}{k}-\frac{r^{k+1}-1}{k+1} \right) + B_1 R_{k} \left( \frac{r^{k}-1}{k^2} - \frac{r^{k} \ln r}{k} \right) \notag \\
    &\quad + \sum_{n=2}^{k} \frac{B_n R_{k+1-n}}{n-1} \left( \frac{r^{k+1-n}-1}{k+1-n}-\frac{r^{k}-1}{k} \right) + B_{k+1} \left( \frac{\ln r}{k}-\frac{r^{k}-1}{k^2} \right) .
\end{align}